\documentclass[aps,onecolumn,tightenlines,amsmath,amssymb,11pt,superscriptaddress,nofootinbib]{revtex4}

\usepackage{graphicx}
\usepackage{amsmath,amssymb,amsfonts,amsthm,stmaryrd,mathtools,mathbbol,bm,physics,tensor,pifont}
\usepackage{soul}
\usepackage{xcolor}
\usepackage{tikz}
\allowdisplaybreaks[1]
\usepackage[bookmarks,linktocpage, colorlinks=true, plainpages = false, citecolor = treegreen,  linkcolor=darkblue, urlcolor = darkblue, filecolor = blue]{hyperref} 

\definecolor{tealgreen}{rgb}{0.0, 0.5, 1.0}
\definecolor{darkblue}{rgb}{0., 0.4, 0.8}
\definecolor{cadmiumred}{rgb}{1., 0., 0.22}
\definecolor{treegreen}{rgb}{0., 0.7, 0.3}

\def\be#1\ee{\begin{align}#1\end{align}}

\def\ba{\begin{eqnarray}}
\def\ea{\end{eqnarray}}
\def\nn{\nonumber}

\usepackage[normalem]{ulem}

\begin{document}

\title{Unified first law and thermodynamics of apparent horizons\\
	in quasi-topological gravity}

\author{Johanna Borissova}
\email{j.borissova@imperial.ac.uk}
\affiliation{Abdus Salam Centre for Theoretical Physics, Imperial College London, London SW7 2AZ, United Kingdom}
\author{Jo\~ao Magueijo}
\email{j.magueijo@imperial.ac.uk}
\affiliation{Abdus Salam Centre for Theoretical Physics, Imperial College London, London SW7 2AZ, United Kingdom}

\begin{abstract}
\bigskip
{\sc Abstract:}  We derive the unified first law for spherically symmetric spacetimes in general quasi-topological gravities. We show that the generating function of the reduced two-dimensional dilaton theory, which in vacuum coincides with the asymptotic mass, acquires the interpretation of a generalised Misner–Sharp energy in the presence of matter. Projecting the unified first law along apparent horizons extends the Wald entropy of static black holes to dynamical black-hole and cosmological apparent horizons, and yields a common entropy function of the areal radius. Using the Lemaître–Tolman–Bondi description of dust, we consider Oppenheimer–Snyder collapse and Einstein–Straus vacuoles. Whenever the dust and vacuum horizons meet, their enclosed masses and entropies agree, whereas the discontinuity in the local work density produces a jump in the dynamical Hayward–Kodama surface gravity. We illustrate this matching for the Hayward model. Finally, we show how the entropy–area relation encodes the characteristic function governing the bulk gravitational dynamics, thereby establishing a holographic connection between black-hole thermodynamics and cosmological evolution.

%We derive the unified first law for spherical black-hole and cosmological apparent horizons in general quasi-topological gravities. These are covariant gravitational theories with second-order field equations on spherically symmetric backgrounds, for which vacuum solutions are static and satisfy $g_{tt} g_{rr}=-1$ in Schwarzschild gauge.
% We show that the generating function of the reduced two-dimensional dilaton theory, equal to the asymptotic mass on-shell in vacuum, becomes the generalised Misner–Sharp energy in the unified first law. The corresponding mass formulae give the first law of black-hole thermodynamics and the generalised Friedmann equations when evaluated at the respective horizons. \note{[Rewrite this sentence to include entropy?]} Using the Lemaître–Tolman–Bondi description of dust, we consider Oppenheimer–Snyder collapse and Einstein–Straus vacuoles. Whenever the dust and vacuum horizons meet, their entropies agree and are given by the same Wald entropy function of the areal radius. The discontinuity in the local work density, however, produces a jump in the dynamical Hayward–Kodama surface gravity. We illustrate this matching for the Hayward model. We finally discuss the holographic implications of our results. 

\noindent

\end{abstract}

\maketitle

\tableofcontents

\bigskip

\section{Introduction}\label{Sec:Introduction}

Arguably one of the most intriguing connections between gravity and thermodynamics is the emergence of similar thermodynamic relations for horizons of different physical origins. In general relativity, the first law of black-hole thermodynamics and the Friedmann equations governing the evolution of the universe can be unified within the framework of apparent-horizon thermodynamics~\cite{Hayward:1997jp,Cai:2005ra,Cai:2006rs,Gong:2007md}. This raises the question of whether this connection is a particular feature of Einstein gravity, or reflects instead a more fundamental structure of gravitational theories in spherical symmetry. We will show here that the fundamental geometrodynamic relations between black-hole and cosmological apparent horizons, including the unified first law, extend to the most general notion of quasi-topological gravity~\cite{Borissova:2026krh,Borissova:2026wmn,Borissova:2026rbi} --- i.e., to $d\geq 4$ gravitational theories whose spherically symmetric sector admits an effective description in terms of integrable two-dimensional second-order dilaton theories. \\

Consider a Schwarzschild vacuum black hole in general relativity. Its horizon obeys the first law of thermodynamics~\footnote{We work in units where $c = \hbar = k_{\text{B}}=1$ and Newton's constant has mass dimension $\qty[G_{\text{N}}]=-2$.} 
\ba
\dd{M} &=& T \dd{S} \,\,=\,\, \frac{\kappa}{8 \pi  G_\text{N}} \dd{A}\,,
\ea
where $M$ is the asymptotic mass, $T = \frac{\kappa}{2 \pi }$ is the Hawking temperature~\cite{Hawking:1975vcx} expressed in terms of the surface gravity $\kappa$ of the static Killing horizon, and $S = \frac{A}{4 G_\text{N}}$ is the Bekenstein--Hawking entropy~\cite{Bekenstein:1973ur,Hawking:1975vcx} proportional to the area $A $ of the horizon.  These thermodynamic relations for static Killing horizons in Einstein gravity can be extended to more general apparent horizons~\cite{Hayward:1997jp,Cai:2005ra,Cai:2006rs,Gong:2007md} ---
the four-dimensional Einstein equations evaluated for spherically symmetric spacetimes with area radius $\varphi$ permit the unified first-law form
\ba\label{eq:UFL}
\dd{E} &=& A \Psi + W \dd{V}\,,
 \ea
 where $E = \frac{\varphi}{2 G_{\text{N}}}  (1-\nabla\varphi \cdot \nabla \varphi)$ is the Misner--Sharp energy~\cite{Misner:1964je,Hayward:1994bu}, $A = 4 \pi \varphi^2$ and $V = \frac{4 \pi}{3}\varphi^3$ are the area and volume of the two-sphere, and $\Psi$ and $W$ are the energy supply and work density extracted from the external matter source.  The Misner--Sharp energy is interpreted as quasi-local mass and is constant in vacuum, but is in general time-dependent in cosmological setups where it measures the mass inside a comoving region indexed by $\varphi$. The unified first law makes the common geometric description of black-hole horizons and cosmological apparent horizons in spherical symmetry manifest.  Its projection along a black-hole trapping horizon gives the thermodynamic first law with entropy equivalent to the Wald entropy~\cite{Wald:1993nt,Iyer:1994ys} for static Killing horizons, but continued dynamically onto a non-stationary trapping horizon. The static definition of surface gravity involving the Killing vector on the Killing horizon is replaced by the dynamical surface gravity defined in terms of the Kodama vector on the apparent horizon~\cite{Kodama:1979vn,Hayward:1997jp,Hayward:2008jq,Cropp:2013zxi}. The unified first law~\eqref{eq:UFL} is well-known and has been extensively studied, cf.~e.g.~\cite{Hayward:1997jp,Cai:2005ra,Cai:2006rs,Gong:2007md,Akbar:2006kj,Sanchez:2022xfh} for applications, and in particular~\cite{Cai:2005ra,Akbar:2006kj,Maeda:2011ii} for a discussion within Lovelock gravities whose spherical reduction yields a subset of the two-dimensional Horndeski theories considered here. \\
 
We will here show that the unified first law can be derived for general quasi-topological gravities~\cite{Borissova:2026krh,Borissova:2026wmn,Borissova:2026rbi} --- i.e., for gravitational theories whose spherical reduction is a second-order dilaton theory so that vacuum solutions are static and can be gauge-fixed to satisfy $g_{tt}g_{rr}=-1$ in Schwarzschild gauge with the asymptotic mass $M$ arising as an integration constant. For general considerations within the associated subclass of two-dimensional Horndeski theories see~\cite{Kunstatter:2015vxa,Taves:2014laa,Boyanov:2025pes,Carballo-Rubio:2025ntd}. The  notion of general quasi-topological gravity includes, but is more general than, polynomial curvature quasi-topological gravities~\cite{Oliva:2010eb,Myers:2010jv,Dehghani:2011vu,Cisterna:2017umf,Bueno:2019ltp,Bueno:2019ycr, Bueno:2022res,Moreno:2023rfl,Bueno:2024dgm,Bueno:2024zsx,Bueno:2024eig,Bueno:2025gjg,Bueno:2025qjk}, including Lovelock gravities~\cite{Lovelock:1970zsf,Lovelock:1971yv}, which, aside from general relativity in four dimensions, exist only in five and higher dimensions. General quasi-topological gravities can be constructed also in four dimensions by allowing the action to depend non-polynomially on the curvature and its derivatives~\cite{Colleaux:2017ibe,Colleaux:2019ckh,Bueno:2025zaj,Borissova:2026wmn,Borissova:2026krh,Colleaux:2026hat}. Crucially, in all these setups the metric function $f(r) = - g_{tt}(r)$ onshell arises from an algebraic equation of the form $\Omega(r,f(r))= M$. This type of Birkhoff theorem, closely related to the integrability properties of the reduced theory, is one of the core properties which ensures that the spherically symmetric sector of quasi-topological gravitational theories admits a unified first-law form. The same generating function whose conservation in vacuum determines the static black-hole geometry, describes the exchange of quasi-local gravitational energy with matter in more general dynamical settings and can be interpreted as the quasi-topological generalisation of the Misner--Sharp mass in general relativity~\cite{Misner:1964je,Hayward:1994bu} --- as suggested especially by the analyses in~\cite{Borissova:2026rbi,BorissovaToAppear,Kunstatter:2015vxa,Maeda:2007uu,Maeda:2011ii,Thaalba:2026abz}. In particular, this function provides the relevant notion of thermodynamic energy in the first law for asymptotically flat black-hole vacuum solutions to general quasi-topological theories~\cite{Borissova:2026rbi}.
% and is the one that drives the inner-horizon instability of black holes with Cauchy horizons~\cite{BorissovaToAppear} just as the Misner-Sharp mass does in general relativity~\cite{Poisson:1989zz,Poisson:1990eh}. 
 Here we will show that this function acquires, in fact, a robust interpretation of thermodynamic  energy, as it allows us to write the spherically reduced equations of general quasi-topological gravities in the form~\eqref{eq:UFL} with $E = \Omega$. We will see that projecting this energy-balance law along a spherical apparent horizon yields a thermodynamic relation involving the Hayward--Kodama surface gravity and an entropy function which coincides with the Wald entropy of the corresponding static Killing horizon. For a given quasi-topological gravitational theory, the same entropy function of the areal radius applies to black-hole and cosmological apparent horizons irrespective of the local matter content. On the other hand, we will also see that the dynamical surface gravity is sensitive to the matter through the work density which enters the unified first law. This distinction becomes particularly transparent in the Lemaître--Tolman--Bondi (LTB) description~\cite{Lemaitre:1933,Tolman:1934,Bondi:1947} of spherically symmetric dust, which allows us to consider matching configurations between black-hole vacuum and dust-cosmological regions~\cite{Oppenheimer:1939ue,Einstein:1945id,Einstein:1946zz,Isichei:2024hsp,Bueno:2025gjg,Bueno:2025zaj,Ling:2026kjp,Bueno:2026wjt}. Our results illustrate how the effective second-order two-dimensional dilaton description of the spherically symmetric sector of higher-dimensional quasi-topological gravitational theories provides a unified framework for black-hole dynamics, cosmological evolution and apparent-horizon thermodynamics, while also exposing the limitations of the thermodynamic analogy between black holes and cosmology.\\
 
The remainder of this article is structured as follows. In Sec.~\ref{Sec:QTGs} we review the spherically reduced equations of motion of general quasi-topological gravities and their application to static vacuum and homogeneous cosmological backgrounds. For simplicity we keep the discussion restricted to four spacetime dimensions. In Sec.~\ref{Sec:Thermodynamics} we establish the thermodynamic relations between black-hole and cosmological apparent horizons by deriving the unified first law and its projections. In Sec.~\ref{Sec:LTBCosmology} we subsequently employ the LTB description of spherically symmetric dust to investigate the thermodynamic properties of horizons across vacuum--to--cosmological matching configurations. Sec.~\ref{Sec:Examples} analyses a few examples to illustrate the previous discussions. We finish with a discussion in Sec.~\ref{Sec:Discussion}.

\section{Four-dimensional quasi-topological gravities}\label{Sec:QTGs}

\subsection{Spherically reduced equations of motion}\label{SecSub:Definition}

We consider four-dimensional gravitational theories,
\ba\label{eq:S}
S[g] &=& \frac{1}{16 \pi G_{\text{N}}}\int \dd[4]{x} \sqrt{-g} \,\mathcal{L}\,, 
\ea
 reduced on spherically symmetric backgrounds,
\ba\label{eq:MetricWarped}
g_{\mu\nu}(x) \dd{x}^\mu \dd{x}^\nu &=&  q_{ab}(y)\dd{y}^a \dd{y}^b + \varphi(y)^2 \dd{\Omega_2^2}\,,
\ea
where $q_{ab}(y)$ is a two-dimensional Lorentzian metric and $\dd{\Omega_2^2} $ the surface element on the unit two-sphere with area $\Omega_2 = 4\pi$. The reduced action is given by
\ba\label{eq:S2D}
S_{\text{2D}}\qty[q,\varphi] &=& \frac{2 \cdot \Omega_{2}}{16 \pi G_{\text{N}}}\int \dd[2]{y} \sqrt{-q} \qty[\frac{1}{2}\varphi^{2}\eval{\mathcal{L}}_{\eqref{eq:MetricWarped}}] \,\,=\vcentcolon \,\, \frac{1}{2 G_{\text{N}}}
\int \dd[2]{y} \sqrt{-q} \,\mathcal{L}_{q,\varphi}\,.
\ea
Herewith the  variation of $S$ in~\eqref{eq:S} with respect to $g^{\mu\nu}$ reduced on~\eqref{eq:MetricWarped} is related to the variations of the reduced action $S_{\text{2D}}$ in~\eqref{eq:S2D} with respect to $q^{ab}$ and $\varphi$  by 
\ba\label{eq:Emunu}
\eval{\mathcal{E}_{\mu\nu}}_{\eqref{eq:MetricWarped}} &\vcentcolon = & \eval{\frac{16 \pi G_{\text{N}}}{\sqrt{-g}} \frac{\var{S}}{\var{g^{\mu\nu}}}}_{\eqref{eq:MetricWarped}} 
\,\,=\,\, \frac{2}{\varphi^{2}}\mathcal{E}_{ab} \delta^a_\mu \delta^b_\nu - \frac{1}{2}\varphi \mathcal{E}_\varphi \gamma_{ij} \delta^i_\mu \delta^j_\nu\,,
\ea
where $\gamma_{ij}$ is the Euclidean metric on the unit two-sphere, and
\ba
\mathcal{E}_{ab} &\vcentcolon =& 
%\frac{16 \pi G_{\text{N}}}{2 \cdot \Omega_2} 
\frac{2 G_{\text{N}}}{\sqrt{-q}} \frac{\var S_{\text{2D}}}{\var q^{ab}}\,, \quad \quad \mathcal{E}_\varphi \,\,\vcentcolon=\,\, 
%\frac{16 \pi G_{\text{N}}}{2 \cdot \Omega_2} 
\frac{2 G_{\text{N}}}{\sqrt{-q}}  \frac{\var S_{\text{2D}}}{\var \varphi}\,.\label{eq:EabPhi}
\ea
By the principle of symmetric criticality for compact symmetry groups~\cite{Palais:1979rca,Deser:2003up,Frausto:2024egp}, reduction and variation commute, i.e., solving the equations of motion derived from the reduced action~\eqref{eq:S2D} is equivalent to solving the equations of motion derived from the full action~\eqref{eq:S} and subsequently reduced on~\eqref{eq:MetricWarped}.\\

The most general notion of four-dimensional quasi-topological gravity~\cite{Borissova:2026krh,Borissova:2026wmn,Borissova:2026rbi} describes gravitational theories~\eqref{eq:S} for which the reduced action~\eqref{eq:S2D} is a two-dimensional Horndeski action~\cite{Horndeski:1974wa,Kobayashi:2011nu,Takahashi:2018yzc,Kobayashi:2019hrl}, i.e., the Lagrangian density takes the form
\ba\label{eq:S2DHorndeski}
\mathcal{L}_{q,\varphi} &=&  h_2(\varphi,\chi)- h_3(\varphi,\chi)\Box \varphi + h_4(\varphi,\chi) \mathcal{R} 
- 2 \partial_\chi h_4(\varphi,\chi)\qty[\qty(\Box \varphi)^2 - \nabla_a \nabla_b \varphi \nabla^a \nabla^b \varphi]\,,\quad \,\,
\ea
where $\nabla_a$ and $\mathcal{R}$ denote the covariant derivative and Ricci scalar associated with $q_{ab}$, $\chi = \nabla_a \varphi \nabla^a \varphi$ is the scalar kinetic term, and the functions $h_i$ are required to satisfy the following constraint~\cite{Borissova:2026krh,Borissova:2026wmn},
\ba \label{eq:Integrability}
\partial_\chi h_2 + \partial_\varphi h_3 - \partial_\varphi^2 h_4 &=& 0
\quad \quad  \Leftrightarrow  \quad  \quad \partial_\chi \alpha - \partial_\varphi \beta \,\,=\,\,0\,,\quad 
\ea
where the two functions $\alpha$ and $\beta$ are defined by
\ba
\alpha(\varphi,\chi) \,\,=\,\, h_2 + \chi \partial_\varphi \qty( h_3  - 2 \partial_\varphi h_4)\,, \quad \quad 
\beta (\varphi,\chi)\,\,=\,\, \chi \partial_\chi \qty(h_3  - 2 \partial_\varphi h_4) - \partial_\varphi h_4 \label{eq:AlphaBeta}\,.
\ea
These two functions determine the equations of motion for the two-dimensional metric and scalar field stated below.
We will supplement these equations by an effective two-dimensional source $t_{ab}$ extracted from a conserved four-dimensional source $T_{\mu\nu}$ in the same way $\mathcal{E}_{ab}$ is extracted from $\mathcal{E}_{\mu\nu}$ in~\eqref{eq:Emunu}, i.e., as
\ba\label{eq:tab}
t_{ab} &=& \frac{1}{2}\varphi^{2} T_{\mu\nu} \delta^\mu_a \delta^\nu_b\,.
\ea 
The angular components of the four-dimensional equations of motion in this case are redundant, as long as $\varphi$ is non-constant, due to the generalised Bianchi identity resulting from diffeomorphism invariance.
Combining the above effective source~\eqref{eq:tab} with the variation of the Horndeski action~\eqref{eq:S2DHorndeski} with respect to $q^{ab}$ as defined in~\eqref{eq:EabPhi} yields the effective two-dimensional equations of motion~\cite{Boyanov:2025pes}
\ba
\mathcal{E}_{ab} & = & 
- \frac{1}{2}\big[\alpha + 2\beta \Box \varphi\big]q_{ab}    +  \beta \nabla_a \nabla_b \varphi \,\,=\,\, 8 \pi G_{\text{N}} t_{ab}\,.\label{eq:EOMqab}
\ea
The solution to the integrability condition~\eqref{eq:Integrability} can be written by means of a generating function $\Omega$ satisfying~\cite{Boyanov:2025pes}
\ba\label{eq:OmegaDef}
\alpha(\varphi,\chi) \,\,=\,\, 
%\frac{16 \pi G_{\text{N}}}{2 \cdot \Omega_2} 
2 G_{\text{N}}
\partial_\varphi  \Omega(\varphi,\chi) \,, \quad \quad \beta(\varphi,\chi) \,\,=\,\, 
%\frac{16 \pi G_{\text{N}}}{2 \cdot \Omega_2} 
2 G_{\text{N}}
 \partial_\chi \Omega(\varphi,\chi)\,,
\ea
with mass dimension $\qty[\Omega] = 1$.
This function in turn determines the vacuum solutions and generalised Friedmann equations of general quasi-topological theories.\\

In this work, at some places, we will focus particularly on a subclass of four-dimensional quasi-topological gravities with generating function of the form
\ba\label{eq:Omegah}
\Omega (\varphi,\chi) &=& 
%\frac{2 \cdot \Omega_2}{16 \pi G_{\text{N}}}  \varphi^3 h(\psi) \,\, = \,\,
 \frac{1}{2 G_{\text{N}}}\varphi^3 h(\psi)\,, \quad \quad \psi(\varphi,\chi) \,\,=\,\, \frac{1-\chi}{\varphi^2}\,,
\ea
where $\psi$ is one of the scalar invariants characterising the Riemann tensor for spherically symmetric metrics~\eqref{eq:MetricWarped}. In this case the gravitational functions $\alpha$ and $\beta$~\eqref{eq:AlphaBeta} are explicitly given by~\cite{Borissova:2026krh,Borissova:2026wmn}
\ba\label{eq:AlphaBetah}
\alpha (\varphi,\chi) &=& \varphi^2 \qty[3 h(\psi) - 2 \psi h'(\psi)]\,, \quad \quad \beta (\varphi,\chi) \,\,=\,\, - \varphi h'(\psi)\,.
\ea
We will then consider the function $h(\psi)$ to be defined on an open interval $\psi \in (0,\psi_{\text{max}})$ and to take values $h(\psi) \in (0,\infty)$. Moreover, we assume that this function is strictly monotonically increasing, i.e., $h'(\psi) > 0$, with $h'(0) =1$ and $h(0)=0$ to guarantee an infrared limit compatible with general relativity.~\footnote{Notice that, by our assumptions on the function $h(\psi)$ above, in this work we exclude black-hole and cosmological solutions combined out of different branches as discussed e.g.~in~\cite{Borissova:2026klg,Borissova:2026prd,Borissova:2026kwu}.} We also consider $h(\psi)$ to have a pole as $\psi \to \psi_{\text{max}}$, the consequences of which we will review in the next subsections. These assumptions imply that an inverse function $H(\varrho)$ of $h(\psi)$ exists, which is defined by
\ba\label{eq:Inverse}
h(\psi) \,\,=\,\, \varrho  \quad \Leftrightarrow \quad \psi \,\,= \,\, H(\varrho)\,, \quad \quad \psi \,\,\in \,\, \qty(0,\psi_{\text{max}})\,, \quad \varrho \,\, \in \,\, (0,\infty)\,.
\ea
At the upper boundary of the domain of definition of $h(\psi)$ we require that the following identities hold~\cite{Borissova:2026kwu,Bueno:2026dln},
\ba\label{eq:LCC}
\psi_{\text{max}} &=& \lim_{\varrho \to \infty} H\qty(\varrho)\,, \quad \quad \lim_{\psi \nearrow \psi_{\text{max}}} h(\psi) \,\, =\,\, \infty\,, \quad \quad \lim_{\psi \nearrow \psi_{\text{max}}} \frac{h(\psi)}{h'(\psi)} \searrow 0\,.
\ea
To simplify notation later, we will introduce a length-scale parameter $\ell$ to denote
\ba\label{eq:PsiMaxl}
\psi_{\text{max}} &=\vcentcolon & \frac{1}{\ell^2} \,\, > \,\, 0\,.
\ea
However, we emphasise that this represents the spherically symmetric sector of only one particular subclass of quasi-topological gravities, and our discussion in Sec.~\ref{SecSub:UnifiedFirstLaw} and Sec.~\ref{Sec:LTBCosmology} is more general.\\

The here adopted definition of a general four-dimensional quasi-topological gravity~\cite{Borissova:2026krh,Borissova:2026wmn,Borissova:2026rbi}, combined with the further assumed particular form of the generating function~\eqref{eq:Omegah} with $h(\psi)$ a power series in $\psi$, not necessarily subject to all the assumptions above, when extended to higher dimensions includes Lovelock theories beyond general relativity~\cite{Lanczos:1938sf,Lovelock:1970zsf,Lovelock:1971yv,Padmanabhan:2013xyr} and more general polynomial curvature quasi-topological gravities~\cite{Oliva:2010eb,Myers:2010jv,Dehghani:2011vu,Cisterna:2017umf,Bueno:2019ltp,Bueno:2019ycr, Bueno:2022res,Moreno:2023rfl,Bueno:2024dgm,Bueno:2024zsx,Bueno:2024eig,Bueno:2025gjg,Bueno:2025qjk} as a particular case, cf.~explicitly~\cite{Borissova:2026krh,Borissova:2026wmn,Borissova:2026rbi,Borissova:2026prd,Bueno:2025qjk,Bueno:2024zsx,Bueno:2025gjg}. Applications of four-dimensional quasi-topological gravities as referred to here include~\cite{Bueno:2025zaj,Borissova:2026wmn,Borissova:2026krh,Borissova:2026klg,Borissova:2026rbi,Borissova:2026prd,Colleaux:2017ibe,Colleaux:2019ckh,Colleaux:2026hat,Konoplya:2026gim,Liu:2026zzd,Liu:2026iou,Kunstatter:2015vxa,Taves:2014laa,Boyanov:2025pes,Carballo-Rubio:2025ntd,Borissova:2026dlz,Arrechea:2026ngi,Carballo-Rubio:2026mvj,Carballo-Rubio:2026out}. Some of these references are based entirely on the two-dimensional field equations~\eqref{eq:EOMqab}. Such analyses acquire a higher-dimensional gravity interpretation once the lifting of two-dimensional Horndeski theories to higher-dimensional gravities has been established~\cite{Borissova:2026krh,Borissova:2026wmn,Colleaux:2017ibe,Colleaux:2019ckh,Bueno:2026bby}. \\

Our main goal here is to establish a connection between black-hole and cosmological solutions to quasi-topological gravities with particular emphasis on a  unified discussion of apparent-horizon thermodynamics~\cite{Hayward:1997jp,Cai:2005ra,Cai:2006rs,Cai:2007bh,Gong:2007md,Sanchez:2022xfh} in these theories, extending the derivation of the thermodynamic first law for vacuum black holes~\cite{Borissova:2026rbi}. 

\subsection{Black-hole vacuum equations and Birkhoff theorem}\label{SecSub:BHs}

We start with a review of the spherically symmetric vacuum solutions to general quasi-topological gravities~\cite{Borissova:2026krh,Borissova:2026wmn,Borissova:2026rbi}. Adopting an ansatz of the form
\ba\label{eq:MetricBH}
g_{\mu\nu}(x) \dd{x}^\mu \dd{x}^\nu &=& - n(t,r)^2f(t,r) \dd{t}^2 + \frac{\dd{r}^2}{f(t,r)} + r^2 \dd{\Omega}_2^2 \,, 
\ea
i.e.,
\ba
q_{ab}(y)\dd{y}^a \dd{y}^b  &=& - n(t,r)^2f(t,r) \dd{t}^2 + \frac{\dd{r}^2}{f(t,r)} \,,\quad \quad 
\varphi(y) \,\,=\,\,  r \,,
\ea
in which case $\chi(t,r) = f(t,r)$,
assuming $\beta \neq 0$ throughout, the independent equations of motion obtained by evaluating~\eqref{eq:EOMqab} are~\cite{Borissova:2026krh,Borissova:2026wmn,Boyanov:2025pes}
\ba
\partial_t f \,\,=\,\, 0 \,,\quad \quad \partial_r n \,\,=\,\, 0\,, \quad \quad  \alpha + \beta \partial_r f \,\,=\,\, 0\,.
\ea
Hence for vacuum solutions $f=f(r)$ and $n=n(t)$, which can be gauge-fixed to $n=1$. The last equation can be written as, and can be integrated to~\cite{Boyanov:2025pes}
\ba\label{eq:OmegaEOM}
\derivative{}{r}\Omega(r,f(r)) \,\,=\,\, 0 \quad \quad \Rightarrow \quad \quad \Omega(r,f(r)) \,\,=\,\, M\,,
\ea
where $M > 0$ is an integration constant equal to the Arnowitt-Deser-Misner (ADM) mass~\cite{Arnowitt:1959ah,Arnowitt:1962hi} of an asymptotically flat solution. 
When the generating function is given by~\eqref{eq:Omegah}, the metric function $f(r)$ satisfies  the algebraic equation
\ba\label{eq:EOMBH}
h(\psi) &=& \frac{2 G_{\text{N}}M}{r^3} \,\, =  \vcentcolon \,\, \varrho_{\text{BH}} \,, \quad \quad \psi \,\,=\,\, \frac{1 - f}{r^2}\,.
\ea
General relativity is described by $h(\psi)=\psi$, which gives the Schwarzschild vacuum spacetime. In this case the generating function $\Omega = \frac{1}{2G_{\text{N}}} r^3 \psi(r,f)$ is equal to the Misner--Sharp energy~\cite{Misner:1964je,Hayward:1997jp}. In more general quasi-topological gravities, several analyses indicate that it is analogously this generating function which provides a reasonable notion of quasi-local mass~\cite{Kunstatter:2015vxa,Borissova:2026rbi,BorissovaToAppear,Maeda:2007uu,Maeda:2011ii}. We will discuss this interpretation  here explicitly by the fact that this function provides the thermodynamic energy in the unified first law. \\
%It is also this generalised mass function which is subject to divergences in the context of mass-inflation type inner-horizon instabilities~\cite{BorissovaToAppear}, just like mass inflation in terms of the Misner-Sharp mass in general relativity~\cite{Poisson:1989zz,Poisson:1990eh}.\\

Above we have introduced the definition of the variable $\varrho_{\text{BH}}$ as an effective Schwarzschild energy-density scale associated with the asymptotic mass.
Making use of the inverse~\eqref{eq:Inverse}
for $\varrho = \varrho_{\text{BH}}$, the solution to~\eqref{eq:EOMBH} can be written as
\ba
f(r) &=&  1 - r^2 H\qty(\varrho_{\text{BH}}) \,.
\ea 
Consider now a given regular black-hole vacuum solution to the above classes of theories, whereby by regularity we refer  to finiteness of polynomial curvature invariants. For metrics of the form~\eqref{eq:MetricBH} with $f=f(r)$ and $n=1$, this can be guaranteed by requiring finiteness of the Kretschmann scalar, cf.~e.g.~\cite{Borissova:2026kwu,Bueno:2026dln}. Such a vacuum solution then necessarily has a de Sitter core, i.e., 
\ba\label{eq:deSitterCore}
f(r) = 1 - \frac{r^2}{\ell^2} + \dots\,,
\ea
 in an expansion around $r=0$, and  moreover it automatically satisfies Markov's limiting curvature conjecture~\cite{Markov:1982rcm,Markov:1984ii} in that polynomical curvature invariants are bounded by an $M$-independent value~\cite{Frolov:2024hhe,Bueno:2025tli,Borissova:2026kwu}. For the curvature scalar $\psi$, this bound can be located by the conditions~\eqref{eq:LCC}.
The limiting-curvature property is generally spoiled in the presence of matter~\cite{Borissova:2026kwu,BorissovaToAppear,Bueno:2026dln,Carballo-Rubio:2026mvj}, and this is for instance what drives the inner-horizon instability in such types of regular black holes~\cite{Borissova:2026kwu,BorissovaToAppear}.

\subsection{Generalised Friedmann equation}\label{SecSub:Cosmology}

Next we will review the relevant dynamical equations of quasi-topological gravities particularised to Friedmann–Lemaître–Robertson–Walker (FLRW)  cosmological backgrounds with spatial curvature $k$,
\ba\label{eq:MetricCosmo}
g_{\mu\nu}(x) \dd{x}^\mu \dd{x}^\nu  &=& - \dd{\tau }^2 + a(\tau)^2\qty[\frac{\dd{r}^2}{1-k r^2}+  r^2 \dd{\Omega_2^2}]\,,
\ea
corresponding to
\ba
q_{ab}(y)\dd{y}^a \dd{y}^b  \,\,=\,\,  - \dd{\tau }^2 + a(\tau)^2\frac{\dd{r}^2}{1-k r^2}\,, \quad \quad 
\varphi(y) \,\,=\,\, a(\tau) r \label{eq:qVarphi}\,.
\ea
This ansatz must be adopted after the reduction of~\eqref{eq:S} on~\eqref{eq:MetricWarped} to a generally covariant two-dimensional theory for $q_{ab}$ and $\varphi$, cf.~the discussions in~\cite{Borissova:2026krh,Colleaux:2017ibe,Colleaux:2019ckh,Bueno:2025zaj}.
The dynamics in the presence of a perfect fluid with energy density $\rho$ and pressure $p$ satisfying the equation of state $p = \omega \rho$ with constant $\omega$, and with conserved stress-energy tensor given in terms of the fluid four-velocity $u^\mu$ as
\ba 
T_{\mu\nu} &=& (\rho + p) u_\mu u_\nu + p g_{\mu\nu}\,,
\ea
for a quasi-topological gravity with generating function~\eqref{eq:Omegah}
is fully encoded in the two equations
\ba\label{eq:EOMCh}
h(\psi) &=& \frac{8 \pi G_{\text{N}}}{3} \rho \,\, = \vcentcolon \,\, \varrho_{\text{C}}\,, \quad \quad \psi \,\,=\,\, \frac{ \dot{a}^2 +k}{a^2}\,, \quad \quad \quad \dot{\rho} \,\,=\,\, - 3 \qty(\omega + 1) \rho \frac{\dot{a}}{a}\,.
\ea
The  former can be understood as a modified Friedmann equation, while the latter represents the conservation equation for the fluid. 
We refer the reader to~\cite{Borissova:2026klg} for details of the above derivation, and to~\cite{Bueno:2025zaj,Bueno:2025gjg,Carballo-Rubio:2026out} for analogue considerations.  \\

The above equations of motion can be recast as a problem for a classical particle in an effective potential. Integrating the fluid conservation equation gives $\varrho_{\text{C}} = \varrho_{\text{C}}(a)$,
\ba
\derivative{\ln(\rho)}{\tau} &=& - 3 (\omega+1) \derivative{\ln(a)}{\tau} 
\,\,\, \quad \,\,\, \Rightarrow \,\,\, \quad \,\,\, \frac{\varrho_{\text{C}}}{\varrho_{\text{C0}}} \,\,=\,\, \qty(\frac{a}{a_0})^{- 3 (\omega+1)}\,, \label{eq:EOMC}
\ea
 or equivalently, for $\omega \neq -1$,
\ba
a(\varrho) &=& a_0\qty(\frac{\varrho_{\text{C}}}{\varrho_{\text{C0}}})^{-\frac{1}{ 3 (\omega+1)}}\,.
\ea
Using the inverse characteristic function~\eqref{eq:Inverse}, the generalised Friedmann equation~\eqref{eq:EOMCh} can be written as
\ba\label{eq:EOMEffectivePotential}
\psi &=& H\qty(\varrho_\text{C}) \,\,\, \quad \,\,\,  \Leftrightarrow  \,\,\, \quad \,\,\,  \dot{a}^2 - a^2 H(\varrho_\text{C}(a)) \,\, = \,\, -k \,\,\, \quad \,\,\,  \Leftrightarrow  \,\,\, \quad \,\,\,  \dot{a}^2 + V_{\text{eff}}(a) \,\,=\,\, E\,.
\ea
This represents a classical particle with energy $E = -k$ in an effective potential $V_{\text{eff}}(a) = - a^2 H(\varrho_{\text{C}}(a))$. The infrared limit is constrained to be given by $V_{\text{eff}}(a) \to - a^2 \varrho_{\text{C}}(a)$. The general implicit solution can be obtained by separating variables,
\ba\label{eq:aSolImplicit}
\dd{\tau} &=& \pm \frac{\dd{a}}{\sqrt{E - V_{\text{eff}}(a)}} \quad \Rightarrow \quad \tau - \tau_0 \,\,=\,\, \pm \int_{a_0}^{a(\tau)} \frac{\dd{\tilde{a}}}{\sqrt{E - V_{\text{eff}}\qty(\tilde{a})}}\,.
\ea

As a side note, it is insightful to compare Markov's condition of a universal upper bound on the energy density of the universe~\cite{Markov:1982rcm,Markov:1984ii} with the corresponding limiting-curvature condition for regular black-hole vacuum solutions~\eqref{eq:LCC}. 
In the case of a linear dependence between $\varrho$ and the Riemann scalar $\psi$,  a limiting energy density for cosmology translates directly into a limiting-curvature condition on this particular scalar quantity, as is the case in general relativity. Indeed, this is how Markov's original proposal is reformulated as a limiting-curvature condition. However, for the quasi-topological theories considered here, which have limiting curvature for regular black holes in vacuum, cf.~\eqref{eq:LCC}, the linear dependence between $h(\psi)$ and $\psi$ is necessarily spoiled. These theories instead, and as a result, may have a divergent energy density in cosmology in the same  ultraviolet limit, as long as we are describing the same domains~\eqref{eq:Inverse}. In other words, by the properties of the generating function $h(\psi)$, a theory with limiting-curvature regular black holes in vacuum may exhibit  onshell divergences of the energy density in cosmological applications in this same limit,
\ba
 \psi \,\,\to \,\, \frac{1}{\ell^2}\quad \quad \Rightarrow \quad \quad f(r) = 1 - \frac{r^2}{\ell^2} + \dots \,, \quad \varrho_{\text{C}} (a)\,\, \to \,\, \infty \,.
\ea 
The implications of $\psi \to \frac{1}{\ell^2}> 0$ for the cosmological geometry depend on the value of the spatial curvature $k$.  Using the effective-potential representation~\eqref{eq:EOMEffectivePotential}, we see that in the above limit,
\ba
\dot{a}^2 -\frac{ a^2}{\ell^2} \,\,=\,\,  - k    \quad \Rightarrow \quad  V_{\text{eff}}(a) \,\,=\,\, - \frac{a^2}{\ell^2} \,.
\ea
The solutions of the limiting Friedmann equation are therefore
\ba
a(\tau) &=& \begin{cases}
 \ell \cosh(\frac{\tau - \tau_0}{\ell})\,, \quad k =1\,,\\
a_0 \, e^{\pm \frac{\tau - \tau_0}{\ell}}\,, \quad k=0\,, \\
 \ell \sinh(\frac{\tau - \tau_0}{\ell})\,, \quad k=-1\,.
\end{cases}
\ea
For $k=1$ the solution can describe a bounce at $\tau = \tau_0$ in the ultraviolet, whereas for $k=0$ the solution is asymptotically de Sitter, cf.~also~\cite{Borissova:2026klg,Bueno:2025gjg,Carballo-Rubio:2026out}. For $k=-1$ there are contracting and expanding branches. Moreover, differentiating the modified Friedmann equation~\eqref{eq:EOMCh} gives, cf.~e.g.~\cite{Borissova:2026klg},
\ba
 \psi \,\,\to \,\, \frac{1}{\ell^2}\quad \Rightarrow \quad 
\frac{\ddot{a}}{a} \,\,=\,\, \psi - \frac{3 (\omega +1)}{2} \frac{h(\psi)}{h'(\psi)} \,\, \to \,\, \frac{1}{\ell^2}\,,
\ea
where we have used the properties~\eqref{eq:LCC} of the function $h(\psi)$ which hold equally in applications to black holes and cosmology. An explicit computation of the Kretschmann scalar in this limit gives
\ba
R_{\mu\nu\rho\sigma} R^{\mu\nu\rho\sigma} &=& \frac{12}{a^4}\qty[a^2 \ddot{a}^2 + \qty(\dot{a}^2 + k)^2] \,\, =\,\, 12 \qty[\qty(\frac{\ddot{a}}{a})^2 + \psi^2] \,\, \to \,\, \frac{24}{\ell^4}\,,
\ea
Note in particular for $k=-1$ that the curvature remains bounded as the scale factor approaches zero at finite proper time.

\section{Thermodynamics of apparent horizons}\label{Sec:Thermodynamics}

\subsection{Formal analogy between black-hole and cosmological variables}\label{SecSub:Dictionary}

We will now first collect a few general analogies between black-hole vacuum solutions,
\ba\label{eq:MetricBHf}
g_{\mu\nu}(x) \dd{x}^\mu \dd{x}^\nu &=& - f(r) \dd{t}^2 + \frac{\dd{r}^2}{f(r)} + r^2 \dd{\Omega}_2^2 \,, 
\ea
and cosmological solutions
\ba\label{eq:MetricCosmo2}
g_{\mu\nu}(x) \dd{x}^\mu \dd{x}^\nu  &=& - \dd{\tau }^2 + a(\tau)^2\qty[\frac{\dd{r}^2}{1-k r^2}+  r^2 \dd{\Omega_2^2}]\,.
\ea
Apparent horizons of a general spherically symmetric metric~\eqref{eq:MetricWarped} are described by the roots of the kinetic invariant of the areal radius $\varphi$, i.e., of
\ba
\chi &=& \nabla_a \varphi \nabla^a \varphi \,.
\ea
For quasi-topological gravities with generating function~\eqref{eq:Omegah}, in both settings this condition onshell can be stated as the following implicit equation defining the  area-radius function on the horizon $\varphi=\varphi_h$,
\ba\label{eq:Horizon}
h\qty(\frac{1}{\varphi_h^2}) &=& \varrho(\varphi_h) \quad \quad \Leftrightarrow \quad \quad \varphi_h \,\,=\,\, \frac{1}{ \sqrt{H\qty(\varrho(\varphi_h))}}\,,
\ea
where we remind the reader that $H(\varrho) > 0$ on the previously specified domain $\varrho \in (0,\infty)$. For now we can collect the main variables and identities in Tables~I and~II.

 \begin{table}[h!]\label{Tab:Dictionary}
 \begin{tabular}{c|c}
 	Variable/Condition & Description \\
 	\hline
 	$\varphi $ & areal radius \\
 	$\chi $ & scalar kinetic term \\
 	$\psi$ & sectional curvature of $2D$ angular planes  \\ 
 	$\Omega (\varphi,\chi) = \frac{1}{2 G_{\text{N}}}\varphi^3 h(\psi)$& theory-generating function ($\sim$ quasi-local mass)  \\
 	 	$\varrho$  & effective Schwarzschild vacuum/cosmological matter energy density \\ 
 	$h(\psi)=\varrho$& generalised vacuum/Friedmann e.o.m. \\
 	$\chi=0$    &  apparent-horizon condition \\

 \end{tabular} \caption{Main variables defining the spherically symmetric sector of a quasi-topological gravity of the type~\eqref{eq:Omegah}.}
 \end{table}

 \begin{table}[h!]\label{Tab:Dictionary2}
	\begin{tabular}{c|c|c}
		Variable/Condition & BH & Cosmology \\
		\hline
		$\varphi $ & $r$ & $ a r$ \\
		$\chi $ & $f$ & $1-\qty[\dot a^2+k]r^2$ \\
		$\psi$  & $\frac{1-f}{r^2} $ & $\frac{\dot{a}^2 + k}{a^2}$\\ 
	$\varrho$  & $ \varrho_{\text{BH}} = \frac{2 G_\text{N}M}{r^3}$ & $\varrho_{\text{C}} = \varrho_{\text{C}0}\qty(\frac{a}{a_0})^{-3(\omega +1)}$\\ 
		$\Omega (\varphi,\chi) =  \frac{1}{2 G_{\text{N}}}\varphi^3 h(\psi) = \frac{1}{2 G_{\text{N}}}\varphi^3 \varrho $& $\Omega = M$ & $\Omega =  \frac{1}{2 G_{\text{N}}}\qty[r a]^3 \varrho$	\\
		$\chi=0$    &  $ r_h=\frac{1}{\sqrt{H\qty(\varrho_\text{BH}(r_h))}}$ & $\varphi_h=\frac{1}{\sqrt{H\qty(\varrho_\text{C}(\varphi_h))}}$\\
		
	\end{tabular} \caption{Relevant quantities and identities for vacuum black-hole versus cosmological solutions.}
\end{table}

The generating function $\Omega(\varphi,\chi)$ is constant in a black-hole vacuum, whereas in the time-dependent cosmological setting it describes the mass inside a comoving region indexed by $r$. This will become particularly clear within the LTB formalism for a dust fluid discussed in Sec.~\ref{Sec:LTBCosmology}. In this case, i.e., for $\omega =0$, this function is time-independent, while for radiation, i.e., for $\omega =\frac{1}{3}$, it evolves as $\sim \frac{1}{a}$.  In vacuum we will denote by $r=r_h$ the outermost zero  of $f(r)$. Such an apparent horizon of the black hole is automatically a static Killing horizon. Since $\psi \in (0,\psi_{\text{max}})$, it must in any case be $r_h > \ell$.  In cosmology we have
\ba
\varphi^k_h &\vcentcolon =& r^k_h a \,\,\vcentcolon=\,\, \sqrt{\frac{a^2}{\dot{a}^2 + k}} \,\, > \,\, \ell\,.
\ea
When the spatial curvature $k$ is negligible, this is just the Hubble length $\varphi_h^0 = \frac{a}{\dot{a}}$ while $r_h^0 = \frac{\varphi_h}{a} = \frac{1}{\dot{a}}$ is the comoving Hubble length. This quantity increasing in time is referred to as the horizon problem and is evaded by accelerated expansion, i.e., cosmic inflation,
\ba
\dot{r}_h^0 &=& -\frac{\ddot{a}}{\dot{a}^2} \,\,<\,\, 0 \quad \Rightarrow \quad \frac{\ddot{a}}{a} \,\,=\,\, \psi \qty[1 - \frac{3}{2}(\omega +1) \frac{h(\psi)}{\psi h'(\psi)}]\,\,> \,\, 0 \quad \Rightarrow \quad \frac{h(\psi)}{\psi h'(\psi)} \,\,<\,\, \frac{2}{3}\frac{1}{1+\omega}\,,\quad 
\ea
where we have used the equations of motion~\eqref{eq:EOMCh} and assume $\omega > -1$. This holds for $k=0$, in which case $\psi = \frac{\dot{a}^2}{a^2}$ is just the squared Hubble parameter, and we assume $a > 0$ above. Notably, the theory-dependent ratio in the second term is also what drives mass inflation, or a departure thereof, at late times upon perturbations of the corresponding regular black holes in an effective Ori model for general relativity~\cite{Borissova:2026kwu}.
However, we emphasise that the above formula determining the apparent horizon~\eqref{eq:Horizon} applies to general theories once the inverse $\psi = H(\varrho)$ is determined.

\subsection{Thermodynamics of static spherically symmetric black-hole horizons}

The generating function $\Omega$ determines the horizon thermodynamics of a vacuum black hole in general quasi-topological theories~\cite{Borissova:2026rbi}. The integrated onshell relation~\eqref{eq:OmegaEOM} holds at any value of $r$, and in particular at the event horizon $r=r_h$ corresponding to the most outer zero of $f(r)$. Denoting $\Omega_h \vcentcolon= \Omega\qty(r_h,0)$ and similarly for other functions of $\varphi$ and $\chi$, the first law of thermodynamics associated with the Killing event horizon of a stationary vacuum black hole can be derived in terms of the change in this quasi-local mass function as~\cite{Borissova:2026rbi}
\ba\label{eq:FirstLaw}
\dd{\Omega_h} &=& \qty(\partial_{r}\Omega)_h \dd{r_h} \,\,=\,\, -  \qty(\partial_f \Omega)_h f'(r_h) \dd{r_h} \,\,=\,\, T_h \dd{S_h}\,,
\ea
where 
\ba\label{eq:T}
T_h &=& \frac{\kappa_h}{2 \pi} \,\,\vcentcolon=\,\,  \frac{f'(r_h)}{4 \pi} \,\,=\,\,  - \frac{1}{4 \pi} \frac{\alpha_h}{\beta_h} 
\ea 
is the Hawking temperature of a non-extremal outer horizon computed by means of the standard Euclidean Wick-rotation trick~\cite{Gibbons:1976ue,Hawking:1978jz} and expressed onshell for a solution using~\eqref{eq:OmegaEOM}. Moreover, $\kappa_h = \frac{1}{2}f'(r_h)>0$ is the corresponding surface gravity of the horizon, and
\ba\label{eq:SWald}
S_h &=& -4 \pi \int \dd{r_h} \qty(\partial_f \Omega)_h \,\,=\,\,  - 
%\frac{2 \cdot \Omega_2}{8 G_{\text{N}}}
\frac{\pi}{G_{\text{N}}}
\int \dd{\psi_h} \frac{h'\qty(\psi_h)}{\psi_h^2}
\ea
is the Wald entropy derived for a solution with dilaton coupling given by~\cite{Borissova:2026rbi}
\ba
h_4(\varphi,\chi) &=& - 
%\frac{16 \pi G_{\text{N}}}{2 \cdot \Omega_2}
2 G_{\text{N}}
 \int \dd{\varphi} \partial_\chi \Omega(\varphi,\chi)\,.
\ea
Note that
\ba\label{eq:SWaldDerivative}
\derivative{S_h}{r_h} &=& - 4 \pi \qty(\partial_f \Omega)_h 
%\,\,=\,\, - 4 \pi \qty[\frac{2 \cdot \Omega_2}{16 \pi G_{\text{N}}}] \beta_h 
\,\,=\,\, 
-  \frac{2 \pi }{G_{\text{N}}} \beta_h\,,
\ea
where we have used~\eqref{eq:OmegaDef}. The previous identities
suggest the definition of a generalised vacuum $(v)$ surface-gravity function
\ba\label{eq:KappaGuess}
\kappa_v(\varphi,\chi) &\vcentcolon =& -\frac{1}{2} \frac{\alpha}{\beta}\,,
\ea
%cf.~\cite{BorissovaToAppear} for a related observation in the context of mass inflation triggered by a .
which is indeed is equivalent to the geometric definition of dynamical surface gravity for more general trapping horizons~\cite{Hayward:1997jp,Cai:2006rs,Hayward:2008jq,Cropp:2013zxi} evaluated onshell in vacuum for the theories considered here, cf.~also~\cite{BorissovaToAppear} for an analogue identification in the presence of a traceless two-dimensional source~\eqref{eq:tab}. We will now discuss explicitly the extension of this definition to more general apparent horizons.

\subsection{Unified first law and apparent-horizon thermodynamics}\label{SecSub:UnifiedFirstLaw}

Our goal in the following is to generalise the discussion of  thermodynamics of spherical black-hole and cosmological apparent horizons in Einstein gravity~\cite{Hayward:1997jp,Cai:2005ra,Cai:2006rs,Gong:2007md,Hayward:2008jq} to more general quasi-topological gravities. We start from a spherically symmetric line element~\eqref{eq:MetricWarped} with areal radius $\varphi(y)$, which for convenience we display here again,
 \ba\label{eq:MetricWarpedAgain}
 g_{\mu\nu}(x) \dd{x}^\mu \dd{x}^\nu &=&  q_{ab}(y)\dd{y}^a \dd{y}^b + \varphi(y)^2 \dd{\Omega_2^2}\,.
 \ea
An apparent horizon is described by the condition $\chi= \nabla_a \varphi \nabla^a \varphi= 0$. Introducing the purely geometric definition of dynamical Hayward--Kodama surface gravity $\kappa$~\cite{Hayward:1997jp,Cai:2006rs,Hayward:2008jq}  by
\ba\label{eq:KappaGeometric}
\kappa &\vcentcolon =& \frac{1}{2} \Box \varphi\,,
\ea
from the trace equation of the field equations~\eqref{eq:EOMqab}, we obtain onshell
\ba\label{eq:KappaOnshell}
\kappa &  = & \frac{1}{2}\Box \varphi \,\,=\,\, - \frac{1}{2\beta}\qty[\alpha +  8 \pi G_{\text{N}} t ]  \,,
\ea
where $t = t_a^a$ is the trace of the effective two-dimensional source~\eqref{eq:tab}. In vacuum and for a traceless source this recovers the previous identification~\eqref{eq:KappaGuess}.
Substituting the trace equation back into~\eqref{eq:EOMqab} yields
\ba
\frac{1}{2}\alpha q_{ab} +  \beta \nabla_a \nabla_b  \varphi  &=&  8 \pi G_{\text{N}}\qty[t_{ab} -   t q_{ab}] \,.\label{eq:EOMqabtraceused}
\ea
Now contracting this equation with $\nabla^b \varphi$ and using metric compatibility of the covariant derivative $\nabla_a$, we obtain
\ba\label{eq:DOmega}
\nabla_a \Omega &=& \frac{1}{2 G_\text{N}} \qty[\alpha \nabla_a \varphi + \beta \nabla_a \chi] \,\,=\,\,  8 \pi \qty[t\indices{_a^b}\nabla_b \varphi - t \nabla_a \varphi] \,\,=\,\, 4 \pi \varphi^2 \qty[T\indices{_a^b}\nabla_b \varphi - T\indices{_c^c} \nabla_a \varphi]  \,,
\ea
where we have used the defining relations~\eqref{eq:OmegaDef} and in the last step  traded the components of the two-dimensional source $t_{ab}$ for those of the four-dimensional  one $T_{\mu\nu}$ using~\eqref{eq:tab}. Introducing the work density $W$ and energy-supply covector $\Psi^a$~\cite{Hayward:1997jp},
\ba\label{eq:WPsi}
W \,\,\vcentcolon=\,\, - \frac{1}{2}T\indices{_c^c}\,\,=\,\, - \frac{1}{\varphi^2}t \,, \quad \quad \Psi_a \,\,\vcentcolon =\,\, T\indices{_a^b} \nabla_b \varphi + W \nabla_a \varphi\,,
\ea
as well as area and volume of the two-sphere with radius $\varphi$,
\ba
A \,\,\vcentcolon =\,\, 4 \pi \varphi^2\,, \quad \quad V \,\, \vcentcolon =\,\, \frac{4 \pi }{3} \varphi^3 \quad \quad \Rightarrow \quad \quad \nabla_a V \,\,=\,\, A \nabla_a \varphi\,,
\ea
we can write equation~\eqref{eq:DOmega} as
\ba\label{eq:DOmegaFirstLaw}
\nabla_a \Omega &=& A \Psi_a + W \nabla_a V\,, \quad \quad A \Psi_a \,\,=\,\, \frac{1}{2 G_{\text{N}}} \qty[\beta \nabla_a \chi - 2 \beta \kappa \nabla_a \varphi]\,,
\ea
with $\kappa$ given in~\eqref{eq:KappaOnshell}.
Equivalently, in differential notation,
\ba\label{eq:DOmegaDifferential}
\dd{\Omega} &=& A \Psi + W \dd{V}\,, \quad \quad \Psi = \Psi_a \dd{y}^a\,.
\ea
This result represents  the unified first law extended to general quasi-topological gravities with generating function $\Omega$. \\

Projecting~\eqref{eq:DOmegaFirstLaw} along an apparent horizon with areal radius $\varphi = \varphi_h$ and tangent $z^a$, i.e., a vector such that
\ba
\nabla_z \chi &=& z^a \nabla_a \chi \,\,=\,\, 0\,,
\ea
and denoting $\mathcal{F}_h \vcentcolon= \mathcal{F}(\varphi_h,0)$ for any function $\mathcal{F}(\varphi,\chi)$,
gives
\ba
\nabla_z \Omega &=& - \frac{1}{G_{\text{N}}} \beta_h \kappa_h \nabla_z \varphi + W_h \nabla_z V \,\,=\vcentcolon\,\, \frac{\kappa_h}{2\pi} \nabla_z S + W_h \nabla_z V\,,
\ea
or equivalently, in differential notation
\ba\label{eq:FirstLawUnified}
\dd{\Omega}_h &=& - \frac{1}{G_{\text{N}}} \beta_h \kappa_h \dd{\varphi_h} + W_h \dd{V}_h \,\,=\vcentcolon\,\, \frac{\kappa_h}{2\pi } \dd{S_h} + W_h \dd{V}_h  \,,
\ea
where we have identified
\ba\label{eq:SIdentification}
\dd{S}_h &\vcentcolon=& - \frac{2 \pi}{G_{\text{N}}}\beta_h  \dd{\varphi_h} \quad \quad  \Rightarrow \quad\quad  S_h\qty(\varphi_h) \,\,=\,\, - \frac{2 \pi}{G_\text{N}} \int_{\varphi_0 > \ell}^{\varphi_h} \dd{\tilde{\varphi}} \beta\qty(\tilde{\varphi},0) + S_0\,,
\ea
and $S_0$ in the integrated expression is an integration constant.
For general relativity, $\beta_h = - \varphi_h$ and this identification yields the standard area law $S_h = \frac{\pi \varphi_h^2}{G_{\text{N}}}$ up to a constant.
Applying the previous formulea more generally to the subclass of quasi-topological theories with generating function~\eqref{eq:Omegah}, using~\eqref{eq:AlphaBetah} and~\eqref{eq:WPsi}, the dynamical surface gravity~\eqref{eq:KappaOnshell} is given by
\ba\label{eq:KappaOnshellh}
\kappa &=& - \frac{1}{2\beta}\qty[\alpha +  8 \pi G_{\text{N}} t ]  \,\,=\,\, \frac{1}{2 \varphi h'(\psi)}\qty[\varphi^2 \qty(3 h(\psi) - 2 \psi h'(\psi)) + 8 \pi G_{\text{N}} t]\nn\\
&=&  \frac{\varphi}{2 h'(\psi)}\qty[3 h(\psi) - 2 \psi h'(\psi) - 8 \pi G_{\text{N}} W]\,\, = \,\,   \frac{\varphi}{2 h'(\psi)}\qty[3 h(\psi) - 8 \pi G_{\text{N}} W] - \varphi \psi\,.
\ea
The term containing $W$ provides the matter correction to the vacuum expression. Evaluating this  function on an apparent horizon, where $\varphi = \varphi_h$, $\chi_h =0$ and $\psi_h = \frac{1}{\varphi_h^2}$, gives
\ba
\kappa_h &=&  \frac{\varphi_h}{2 h'\qty(\frac{1}{\varphi_h^2})}\qty[3 h\qty(\frac{1}{\varphi_h^2})- 8 \pi G_{\text{N}} W_h] - \frac{1}{\varphi_h}\,,
\ea
whereas the entropy prescription~\eqref{eq:SIdentification} is determined by
\ba\label{eq:SDerivative}
\derivative{S_h}{\varphi_h} &=& - \frac{2 \pi \beta_h}{G_{\text{N}}} \,\,=\,\, \frac{2 \pi}{G_{\text{N}}} \varphi_h h'\qty(\frac{1}{\varphi_h^2})\,.
\ea
This is equivalent to the Wald entropy computed for a static vacuum solution~\cite{Borissova:2026rbi,Bueno:2024dgm,Hennigar:2025yqm,Aguayo:2025xfi}, cf.~\eqref{eq:SWaldDerivative}, but now continued to dynamical spherical apparent horizons. The same function $S_h\qty(\varphi_h)$ applies in vacuum and homogenous cosmological regions to yield the unified first law~\eqref{eq:DOmegaDifferential}.

\section{Black holes and dust cosmology in LTB form}\label{Sec:LTBCosmology}

We will now consider a supplementary framework connecting black-hole vacuum and cosmological solutions in the case of pressureless dust. Assuming no shell-crossing,  Einstein gravity minimally coupled to pressureless dust admits the
Lema\^{\i}tre--Tolman--Bondi (LTB) form of the line element on a regular comoving
patch~\cite{Isichei:2024hsp},
\ba\label{eq:MetricLTB}
\dd{s}^2 &=& -\dd{\tau}^2 +\frac{R'(\tau,x)^2}{1 - K(x)} \dd{x}^2+ R(\tau,x)^2 \dd{\Omega}_2^2\,,
\ea
corresponding to
\ba
q_{ab}(y)\dd{y}^a \dd{y}^b  \,\,=\,\, -\dd{\tau}^2 +\frac{R'(\tau,x)^2}{1- K(x)} \dd{x}^2\,, \quad \quad 
\varphi(y) \,\,=\,\, R(\tau,x)\label{eq:qVarphiLTB}\,.
\ea
Here and below dots and primes denote derivatives with respect to proper time
$\tau$ and shell label $x$, and $K(x)$ is the curvature profile. We will see below that this description extends analogously to general quasi-topological gravities.
The scalar field kinetic term and curvature scalar $\psi$ for the above ansatz are explicitly 
\ba
\chi &=& 1-K(x)-\dot{R}^2\,,\\
\psi &=& \frac{\dot{R}^2 + K(x)}{R^2}\,.
\ea
The energy-momentum tensor for comoving pressureless dust with four-velocity $u^\mu = \delta^\mu_\tau = (1,0,0,0)$ and energy density $\rho(\tau,x)$ is
\ba
T_{\mu\nu} &=& \rho(\tau,x)u_\mu u_\nu  \quad \Rightarrow \quad t_{ab} \,\,=\,\, \frac{1}{2}\varphi^2\, \rho \delta_a^\tau \delta_b^\tau\,,
\ea
and its conservation $\nabla_\mu T^{\mu\nu} = 0$ gives
\ba
\dot{\rho} + \rho \qty[\frac{2 \dot{R}}{R} + \frac{\dot{R}'}{R'}] &=& 0\,.
\ea
An explicit evaluation of the reduced two-dimensional covariant equations of motion~\eqref{eq:EOMqab} for this ansatz yields
\ba
\mathcal{E}_{\tau\tau} &=& \frac{1}{2}\qty[\alpha - \frac{\beta}{R'}\qty[K' + 2 \dot{R} \dot{R}'] ] \,\,=\,\, \frac{8 \pi G_{\text{N}}}{2} R^2 \rho \,,\\
\mathcal{E}_{\tau x} &=& 0\,,\\
\mathcal{E}_{xx} &=& -\frac{R'^2}{2\qty[1 - K]}\qty[\alpha - 2 \beta \ddot{R}] \,\,=\,\, 0\,.
\ea
The defining relations for the generating function $\Omega$ are~\eqref{eq:OmegaDef}, and differentiation with respect to $x$ gives
\ba
\Omega' & \vcentcolon =& \derivative{}{x} \Omega(\varphi,\chi) \,\,=\,\, 
%\frac{2 \cdot \Omega_2}{16 \pi G_{\text{N}}}
\frac{1}{2G_{\text{N}}}
\qty[\alpha R' + \beta \chi'] \,\,=\,\, \frac{1}{2G_{\text{N}}}\qty[\alpha R' - \beta \qty[K' + 2 \dot{R} \dot{R}']]\,.
\ea
This allows us to write the $\tau\tau$-equation as
\ba\label{eq:EqTauTauRewritten}
%\frac{16 \pi G_{\text{N}}}{2 \cdot \Omega_2}
\frac{\Omega'}{2 R'} &=& 2 \pi R^2 \rho\,.
\ea
At the same time, notice that the $xx$-equation implies
\ba
\dot{\Omega} & \vcentcolon =& \derivative{}{\tau} \Omega(\varphi,\chi) \,\,=\,\, 
%\frac{2 \cdot \Omega_2}{16 \pi G_{\text{N}}} 
\frac{1}{2G_{\text{N}}}
\qty[\alpha \dot{R} + \beta \dot{\chi}] \,\,=\,\,
% \frac{2 \cdot \Omega_2}{16 \pi G_{\text{N}}}
\frac{1}{2G_{\text{N}}}
\qty[\alpha \dot{R} - 2 \beta \dot{R} \ddot{R} ]\,\,=\,\,
%\frac{2 \cdot \Omega_2}{16 \pi G_{\text{N}}}
\frac{1}{2G_{\text{N}}}
\qty[\dot{R}\qty[\alpha - 2 \beta \ddot{R}]] \,\, =\,\, 0\,,\quad 
\ea
so that this quasi-local mass function onshell is $\tau$-independent,
\ba\label{eq:Omegamx}
\Omega(\tau,x) &= \vcentcolon &
M(x)\,, \quad \quad \dot{M}(x)\,\,=\,\, 0\,,
\ea
while~\eqref{eq:EqTauTauRewritten} then gives
\ba
M'(x) &=& 4 \pi  \rho R^2 R' \,.
\ea
Hence the generalised Misner--Sharp mass $\Omega$ is given by 
\ba\label{eq:OmegaMx}
\Omega(x) &=& M(x) \,\,=\,\, 4 \pi \int \dd{x} \rho R^2 R' \,.
\ea
Whenever $K(x) \neq 0$, this result differs from the proper mass $\mathcal{M}$ of the dust inside the shell~\cite{Beckedorff1962,MTW1973,ZeldovichNovikov1983,Stephani1990,GellerBloomfieldGuth2018,Isichei:2024hsp}. The latter is 
\ba
\mathcal{M} &=& \int \dd[3]{x} \sqrt{h} \, \rho \,\, =\,\, 4 \pi  \int \dd{x \frac{R^2 R'}{\sqrt{1- K}}} \,\rho \,,
\ea
where, with a temporary abuse of notation, $h$ denotes the determinant of the three-dimensional induced spatial metric on constant-$\tau$ hypersurfaces. 
Using now explicitly the form of the generating function for the types of quasi-topological theories considered here~\eqref{eq:Omegah}, i.e.,~$\Omega(\varphi,\chi) = \frac{1}{2 G_{\text{N}}}\varphi^3 h(\psi)$, equation~\eqref{eq:Omegamx} becomes
\ba\label{eq:EOMLTB}
h\qty( \frac{\dot{R}^2 + K(x)}{R^2}) &=& \frac{2 G_{\text{N}}M(x)}{R^3}\,.
\ea
The translation between homogenous dust in FLRW and LTB form is concretely given by
\ba
\varphi \,\,=\,\, R (\tau,x) \,\,=\,\,  a(\tau) x\,, \quad \quad  K(x) \,\,= \,\, k x^2\,, \quad \quad 
2 G_{\text{N}} M(x) \,\,=\,\, \varphi^3 \varrho_{\text{C}}(a) 
\,\sim  \,
%\, \qty[a^3 x^3]\frac{1}{a^3} \,\sim \, 
x^3\,,
\ea
while in vacuum $\chi = f(\varphi, M(x))$ by inverting~\eqref{eq:EOMLTB} with $M(x) = M$ constant. 
For related discussions in Hamiltonian form see~\cite{Ling:2026kjp}. One may verify explicitly that with the above identities equation~\eqref{eq:EOMLTB} is equivalent to~\eqref{eq:EOMCh} for dust. Notice also the formal analogy $r \leftrightarrow a$ between black-hole vacuum~\eqref{eq:MetricBHf} and cosmological~\eqref{eq:MetricCosmo2} solutions in this case~\cite{Bueno:2025gjg}, 
\ba
h\qty(\psi_{\text{BH}}) \,\,=\,\, \frac{2 G_{\text{N}}M}{r^3} \quad\leftrightarrow \quad h\qty(\psi_{\text{C}}) \,\,=\,\, \varrho_{\text{C}0} \qty(\frac{a}{a_0})^{-3} \,\, =\,\, \frac{\varrho_{\text{C}0} a_0^3}{a^3}\,,
\ea
with the arguments given in~\eqref{eq:EOMBH} and~\eqref{eq:EOMCh}, respectively.\\

 The condition $\chi = 0$ detecting an apparent horizon in LTB form is
\ba\label{eq:HorizonLTB}
h\qty(\frac{1}{R_h^2}) &=& \frac{2 G_\text{N}M\qty(x_h)}{R_h^3} \,\, = \vcentcolon \,\, \varrho_h\,, \quad \quad R_h \,\,=\,\, R(\tau,x_h) \quad \quad \Leftrightarrow \quad \quad R_h \,\,=\,\, \frac{1}{\sqrt{H\qty(\varrho_h)}}\,,
\ea
where we have again used the inverse characteristic function~\eqref{eq:Inverse}.
The unified first law~\eqref{eq:FirstLawUnified} then applies with
\ba
\dd{\Omega}_h &=& M'\qty(x_h) \dd{x}_h\,, \quad \quad W_h \,\,=\,\, \frac{1}{2}\rho_h\,, \quad \quad \dd{S}_h \,\,=\,\, \frac{2\pi}{G_{\text{N}}} R_h h'\qty(\frac{1}{R_h^2}) \dd{R}_h\,.
\ea

\section{Examples}\label{Sec:Examples}

In this section we will illustrate the considerations developed so far with two examples.
% drawn from the literature, plus a final one which is original to the best of our knowledge. 

\subsection{Oppenheimer--Snyder collapse and Einstein--Straus vacuole}\label{SecSub:OSESVacuole}

The LTB framework discussed in the previous section allows us to consider matching configurations connecting black-hole vacuum and cosmological solutions. We will use such matching to illustrate that, while the entropy prescription~\eqref{eq:SIdentification} carries across naturally from static black-hole horizons to cosmological apparent horizons, a common equilibrium temperature does not follow. Essentially, this is because the surface gravity~\eqref{eq:KappaOnshell} in general exhibits a jump across a black-hole-vacuum--to--cosmological matching.

To see this, we will consider Oppenheimer--Snyder collapse~\cite{Oppenheimer:1939ue} and an Einstein--Straus vacuole~\cite{Einstein:1945id,Einstein:1946zz}. In both scenarios, spherically symmetric dust is matched to a spherically symmetric vacuum region, cf.~e.g.~\cite{Isichei:2024hsp,Ling:2026kjp}. 
The former setup has been addressed previously in quasi-topological gravities taking into account the generalised junction conditions e.g.~in~\cite{Bueno:2025gjg,Bueno:2025zaj,Bueno:2026wjt}.
 We will denote by $x_b$ the comoving shell, which separates the dust and vacuum regions, and by
\ba
R_b &=& R(\tau,x_b)=a(\tau)x_b
\ea
 its areal radius.
   Within the LTB prescription, the quasi-local mass function~\eqref{eq:OmegaMx} on both sides is given by
 \ba
 M(x) &=&  \begin{cases}
M_b\qty(\frac{x}{x_b})^3\,, \quad  \text{dust $(d)$} \,,\\
M_b\,, \quad \quad \text{vacuum $(v)$}\,,
 \end{cases}
 \ea
where $M_b = M(x_b)$ is a constant. Continuity of the quasi-local gravitational mass $\Omega$ across the comoving boundary requires
\ba\label{eq:MassMatching}
M_b &=& \frac{4\pi}{3}\rho R_b^3\,.
\ea
The equations of motion~\eqref{eq:EOMLTB} on the two sides of the boundary then imply
\ba
\dot{R}_b^2 + K_b &=& R_b^2 H\qty(\frac{2 G_{\text{N}}M_b}{R_b^3})\,,
\ea
where $K_b = K(x_b) = k x_b^2$ and we have used the inverse~\eqref{eq:Inverse}. Notice that the static vacuum  metric function is given by
\ba\label{eq:fR}
f\qty(R) &=& 1 - R^2 H\qty(\frac{2 G_{\text{N}}M_b}{R^3})\,.
\ea
The boundary trajectory therefore satisfies
\ba
\dot{R}_b^2 + f(R_b) &=& 1 - K_b \,\, =\vcentcolon\,\, E_b^2\,.
\ea
This is the equation for a radial timelike geodesic in the vacuum
spacetime with energy per unit mass $E_b$. It also verifies the
junction conditions at the comoving boundary. The induced metric is
the same on both dust and vacuum sides, and for a unit normal $n^a$ pointing towards
increasing areal radius the boundary equation gives
\ba
\eval{n^a\nabla_a R}_{d}
&  =&  \sqrt{1-K_b}
 \,\, =\,\, \sqrt{\dot R_b^2+f(R_b)}
 \,\, = \,\, \eval{n^a\nabla_a R}_{v}\,.
\ea
Since $R_b$, $\dot R_b$ and $n^a\nabla_a R$ agree along the boundary,
the spherical junction momenta agree as well~\cite{Bueno:2025gjg,Bueno:2025zaj,Bueno:2026wjt}.
The LTB matching therefore carries no surface layer in either the
Oppenheimer--Snyder or the Einstein--Straus configuration.\\

Now let us consider the apparent horizons in the two regions. In the homogenous dust region, we can use~\eqref{eq:HorizonLTB} together with the mass-matching condition~\eqref{eq:MassMatching} to write
\ba
h\qty(\frac{1}{R_h^2}) &=& \frac{8 \pi G_{\text{N}}}{3} \rho \,\,=\,\, \frac{2 G_{\text{N}}M_b}{R_b^3} \quad \quad \Rightarrow \quad \quad R_h(\tau) \,\,=\,\, \frac{1}{\sqrt{H\qty(\frac{2 G_{\text{N}}M_b}{R_b(\tau)^3})}}\,.
\ea
In the vacuum region, the apparent horizons coincide with Killing horizons whose radii we denote by $r = r_i$, i.e.,
\ba
f(r_i) &=& 0 \quad \quad \Leftrightarrow \quad \quad h\qty(\frac{1}{r_i^2}) \,\,=\,\, \frac{2 G_{\text{N}}M_b}{r_i^3}\,.
\ea
Combining this with~\eqref{eq:fR} yields the following identity relating the vacuum metric function evaluated on the comoving boundary to the apparent-horizon radius of the homogenous   dust region,
\ba\label{eq:fRb}
f(R_b) &=& 1 - \frac{R_b^2}{R_h^2}\,.
\ea
Therefore, whenever the comoving boundary crosses a Killing horizon of the vacuum solution, the apparent horizon of the homogenous dust solution simultaneously intersects the boundary,
\ba\label{eq:Intersection}
R_b \,\,=\,\, r_i \quad \quad \Leftrightarrow \quad \quad R_b \,\,=\,\, R_h\,.
\ea
Whether the respective apparent horizons are contained in the physical spacetime depends on the particular matching configuration. In the Oppenheimer--Snyder setup, the dust region is located  inside the comoving boundary and the vacuum region outside. Hence, the apparent horizon of the dust solution is contained in the physical spacetime whenever $ R_h\leq R_b$, whereas a Killing horizon of the vacuum solution is contained therein whenever $r_i\geq R_b$. According to~\eqref{eq:fRb}, the former condition is equivalent to $f(R_b)\leq 0$. In the Einstein--Straus vacuole this arrangement is reversed, i.e., the vacuum region is located inside the comoving boundary and the homogeneous dust region outside.
The corresponding conditions for the existence of the respective apparent horizons are therefore $R_h\geq R_b$ and $r_i\leq R_b$. In this case, the cosmological apparent horizon is contained in the physical spacetime whenever $f(R_b)\geq 0$.\\

%To futher characterise the apparent horizons in the two scenarios, we consider the expansions of the future-directed radial null congruences associated with the LTB metric~\eqref{eq:MetricLTB},
%\ba
%l^\mu_\pm &=& \qty(1\,,\pm \frac{1}{R'} \sqrt{1-K(x)}\,,0\,,0)\,,
%\ea
%where we assume a regular comoving patch with $R' >0$ and $K(x)<1$. These are given by
%\ba
%\theta_\pm &=& \frac{2}{R} \qty[\dot{R} \pm \sqrt{1-K(x)}]\,.
%\ea
%During Oppenheimer-Snyder collapse, the dust region is characterised by $\theta_+ =0$ and $\theta_- <0$, whereas in the Einstein-Straus vacuole it is characterised by $\theta_- = 0$ and $\theta_+ >0$. The former represent a future trapping horizon, whereas the latter is a past trapping horizon.\\

We will now compare the thermodynamic properties of the apparent horizons on the two sides of the comoving boundary at an intersection~\eqref{eq:Intersection}. At such an intersection, both the areal radius and the quasi-local mass coincide,
\ba
R_b \,\,=\,\, R_h \,\,=\,\, r_i\,, \quad \quad \Omega_h \,\,=\,\, M_b\,.
\ea
The identification of entropy~\eqref{eq:SIdentification} is determined entirely by the areal radius of the apparent horizon for a given theory, and is continuous across the  matching, i.e.,
\ba
S_h^v &=& S_h^d\,.
\ea
Here the same integration constant has been chosen on both sides to drop out. However, this does not hold of the dynamical surface gravity~\eqref{eq:KappaOnshell}. The latter depends also on the local matter content through the work density $W$ defined in~\eqref{eq:WPsi}. At the horizon intersection, the work densities on the two sides of the comoving boundary are given by
\ba
W_h^v \,\,=\,\, 0\,, \quad \quad W_h^d\,\,= \,\,\frac{1}{2} \rho_h\,.
\ea
The gravitational functions $\alpha$ and $\beta$ evaluated on the apparent horizon coincide at the intersection~\eqref{eq:Intersection}, and this leads to a jump of the dynamical surface gravity~\eqref{eq:KappaOnshellh} across the matching,
\ba\label{eq:KappaJump}
\Delta \kappa_h & \vcentcolon =&	\kappa_{h}^d-\kappa_{h}^v \,\,=\,\,  - \frac{4 \pi G_\text{N}}{\beta_h} \qty[t_h^d - t_h^v]
\,\,=\,\, -2\pi G_\text{N}\rho_h R_h \frac{1}{h'\qty(\frac{1}{R_h^2})} \,\,=\,\, -\frac{3}{4} R_h \frac{h\qty(\frac{1}{R_h^2})}{h'\qty(\frac{1}{R_h^2})}\,.\quad 
\ea
This discontinuity in the dynamical surface gravity originates from the discontinuity in the work density which enters the unified first law~\eqref{eq:FirstLawUnified}. In particular, the continuity of the generalised quasi-local mass and horizon entropy does not imply continuity of the dynamical surface gravity. This jump is compatible with the junction conditions because $\kappa_h= \eval{\frac{1}{2} \qty(\Box R)}_h$ contains the second normal derivative of $R$, which can jump even when $n^a\nabla_a R$ is continuous.
As an example, in the case of general relativity,  $h(\psi)=\psi$ and the above relations simplify to
\ba
	S_{h}^v \,\,=\,\,S_{h}^d\,\,=\,\, \frac{\pi R_h^2}{G_\text{N}}\,,
\quad \quad 
\Delta\kappa_h \,\,=\,\,-\frac{3}{4}\frac{1}{R_h}\,.
\ea
Hence we conclude that, while the entropy prescription~\eqref{eq:SIdentification}
carries across naturally from vacuum to cosmological regions, a common equilibrium temperature does
not follow.

\subsection{Hayward matching configuration}\label{SecSub:HaywardLTB}

For completeness, in this subsection we discuss explicitly an example to illustrate the conclusion in the previous subsection. Consider a quasi-topological gravity~\eqref{eq:Omegah} with generating function
\ba
h(\psi) &=& \frac{\psi}{1 -\ell^2 \psi} \quad\Leftrightarrow \quad H(\varrho) \,\,=\,\, \frac{\varrho}{1+\ell^2 \varrho}\,.
\ea
It is straightforward to verify that this choice satisfies all our previous assumptions detailed in Sec.~\ref{Sec:QTGs}, i.e., it has a GR infrared limit $h(\psi) \sim \psi$ for $\psi \to 0$, obeys $h'(\psi) > 0$ for $\psi \in \qty(0,\frac{1}{\ell^2})$ and has a pole on the upper boundary. 
In vacuum, using~\eqref{eq:fR}, this choice generates the Hayward spacetime~\cite{Hayward:2005gi},
\ba
f(R) &=& 1 - \frac{2 G_{\text{N}} M_b R^2}{R^3 + 2 G_{\text{N}} M_b  \ell^2}\,,
\ea
 cf.~\cite{Borissova:2026wmn,Bueno:2024dgm}. The radii $r_i$ of the vacuum Killing horizons are determined by the positive roots of $f(r)$, i.e., of
 \ba
 r_i^3 - 2 G_{\text{N}}M_b  r_i^2 + 2 G_{\text{N}} M_b \ell^2 &=& 0\,.
 \ea
 There are two distinct positive roots provided that $G_{\text{N}}M_b > \frac{3 \sqrt{3}}{4}\ell$. The entropy prescription~\eqref{eq:SDerivative} gives
 \ba
 \derivative{S_h}{R_h} &=& \frac{2 \pi R_h}{G_{\text{N}}} \frac{1}{\qty[1-\frac{\ell^2}{R_h^2}]^2}\,, 
 \ea
 which integrates to
 \ba
 S_h\qty(R_h) &=& \frac{\pi}{G_\text{N}} \qty[R_h^2 + 2 \ell^2 \ln \qty(\frac{R_h^2 - \ell^2}{\ell^2}) - \frac{\ell^4}{R_h^2 - \ell^2}] + S_0\,,
 \ea
 where $S_0$ is an integration constant. As discussed above, this expression applies equally to the vacuum and dust apparent horizons. At the comoving boundary, $R_b = R_h = r_i$, the horizons are assigned the same entropy. Moreover, we compute
 \ba
 \frac{h(\psi_h)}{h'(\psi_h)} &=& \psi_h \qty(1 - \ell^2 \psi_h) \,\,=\,\, \frac{1}{R_h^2} \qty[1 - \frac{\ell^2}{R_h^2}]\,,
 \ea
 and inserting this into~\eqref{eq:KappaJump} gives the discontinuity of the dynamical surface gravity across the comoving boundary,
 \ba
 \Delta \kappa_h &=& - \frac{3}{4} \frac{1}{R_h} \qty[1 - \frac{\ell^2}{R_h^2}]\,.
 \ea
 This discontinuity in the signed dynamical surface gravity in general carries over to the geometric temperature
 \ba
 T_h &=& \frac{\abs{\kappa_h}}{2\pi}\,.
 \ea
 However, since this identification of temperature uses the absolute value of the surface gravity, one may fine-tune a configuration where the temperatures on both sides match. Concretely,
 from the explicit expressions for the surface gravities on both sides
 \ba
 \kappa_h^v &=&  \frac{R_h^2 - 3 \ell^2}{2 R_h^3}\,, \quad \quad \kappa_h^d \,\,=\,\, -\frac{R_h^2 + 3 \ell^2}{4 R_h^3}\,,
 \ea
 we obtain
 \ba
 T_h^v &=& \frac{\abs{R_h^2 - 3 \ell^2}}{4 \pi R_h^3}\,, \quad \quad T_h^d \,\,=\,\, \frac{R_h^2 + 3 \ell^2}{8 \pi R_h^3}\,.
 \ea
 Their ratio is
 \ba
 \frac{T_h^v}{T_h^d} &=& 2 \frac{\abs{R_h^2 - 3\ell^2}}{R_h^2 + 3 \ell^2}\,,
 \ea
 and equals one when $R_h = 3 \ell$, or equivalently when the mass parameter is given by $ G_{\text{N}} M_b = \frac{27}{16}\ell$. At this particular intersection, the surface gravities on both sides are equal in magnitude but have opposite sign, while both temperatures coincide. Nevertheless, the corresponding trapping horizons differ in the inner and outer character, and this equality of geometric temperatures does not reflect thermal equilibrium.

\section{Discussion}\label{Sec:Discussion}

We have derived the unified first law for spherical apparent horizons in 
quasi-topological gravity with particular focus on four-dimensional theories parametrised by a generating function of the form $\Omega = \frac{1}{2G_\text{N}}\varphi^3 h(\psi)$. This provides a common thermodynamic description of black holes and cosmology. The generating function $\Omega$, which in vacuum is equal to the black-hole mass, from the point of view of the unified first law acquires the interpretation of a generalised Misner--Sharp energy in the presence of matter. 
%Cf.~also~\cite{BorissovaToAppear} establishing that this function drives the inner-horizon instability of vacuum black holes with Cauchy horizons, originally known as (Misner-Sharp) mass  inflation in general relativity~\cite{Poisson:1989zz,Poisson:1990eh}. 
Projecting its balance law along an apparent horizon extends the Wald entropy of a static black hole in general quasi-topological theories~\cite{Borissova:2026rbi} --- to dynamical horizons, such as those of an FLRW universe. For a given theory, black-hole and cosmological horizons obey the same entropy--area-radius relation $S_h(\varphi_h)$. The Oppenheimer--Snyder collapse scenario and Einstein--Straus vacuole moreover allowed us to compare the two horizons at the same spacetime event. When the dust boundary crosses a vacuum Killing horizon, it also meets the dust apparent horizon. The two horizons then have the same areal radius, enclosed mass, and entropy. However, their Hayward--Kodama surface gravities differ because the local work density jumps from $W_h=\frac{1}{2}\rho_h$ in dust to $W_h=0$ in vacuum. As the Hayward example illustrates, the geometric temperatures $T_h = \frac{|\kappa_h|}{2\pi}$ in general differ even at the crossing.\\

There is a classical sense in which the here discovered correspondence is holographic in the original sense proposed by 't Hooft~\cite{tHooft:1993dmi} --- according to which the physical degress of freedom associated with a spatial region admit a description on its boundary. The gravitational origin of this proposal lies in the observation that the entropy of a black hole is determined by its area rather than its volume. In the theories considered here, although the Bekenstein--Hawking area law is modified, the gravitational entropy remains a function of the horizon area alone. Concretely, on a horizon of area $A_h = 4 \pi R_h^2$, it holds $\psi_h=\frac{4\pi}{A_h}$, and the here derived entropy prescription~\eqref{eq:SIdentification} gives
\ba\label{eq:dSdA}
4G_{\mathrm{N}} \derivative{S_h}{A_h}
&=& h' \qty(\frac{4\pi}{A_h})\,.
\ea
Varying the horizon area therefore probes the same characteristic function $h(\psi)$ that governs the gravitational dynamics in the bulk. Conversely, with the vacuum normalisation $h(0)=0$, we can reconstruct this function from the above entropy-area relation,
\ba
h'\qty(\psi) &=& 4 G_\text{N} \eval{\derivative{S_h}{A_h}}_{A_h = \frac{4\pi}{\psi}} \quad \Rightarrow \quad 
h(\psi) \,\,=\,\, 4 G_\text{N} \int_0^\psi \dd{\tilde{\psi}} \eval{\derivative{S_h}{A_h}}_{A_h = \frac{4\pi}{\tilde{\psi}}}\,.
\ea
The same characteristic function enters the generalised Friedmann equation~\eqref{eq:EOMCh}, and hence the entropy-area relation of a family of static black holes simultaneously determines the cosmological evolution over the curvature interval sampled by the horizons, extending the correspondence found previously  in Lovelock gravity~\cite{Cai:2005ra,Maeda:2011ii}. We can formally  make contact with 't Hooft's original picture, in which the Bekenstein--Hawking entropy corresponds to a constant number of degrees of freedom per unit area, by introducing an effective holographic gravitational coupling
\ba
G_\text{hol}(\psi) &\vcentcolon = &
%- \frac{\varphi G_\text{N}}{\beta(\varphi,\chi)} \,\,=\,\, 
 \frac{G_\text{N}}{h'(\psi)}   \quad \Rightarrow \quad 
\dd{S_h} \,\,=\,\, \frac{\dd{A_h}}{4 G_\text{hol}(\psi_h)}\,.
\ea

\begin{acknowledgments}
	
This work was supported by STFC Consolidated Grant ST/X000575/1 and Consolidated Award UKRI4230.
	
\end{acknowledgments}

\bibliographystyle{jhep}
\bibliography{references}

@article{Maeda:2011ii,
	author = "Maeda, Hideki and Willison, Steven and Ray, Sourya",
	title = "{Lovelock black holes with maximally symmetric horizons}",
	eprint = "1103.4184",
	archivePrefix = "arXiv",
	primaryClass = "gr-qc",
	reportNumber = "CECS-PHY-11-02",
	doi = "10.1088/0264-9381/28/16/165005",
	journal = "Class. Quant. Grav.",
	volume = "28",
	pages = "165005",
	year = "2011"
}

@article{Lemaitre:1933,
	author  = {Lema{\^i}tre, Georges},
	title   = {L'Univers en expansion},
	journal = {Ann. Soc. Sci. Bruxelles A},
	volume  = {53},
	pages   = {51--85},
	year    = {1933}
}

@article{Tolman:1934,
	author  = {Tolman, Richard C.},
	title   = {Effect of inhomogeneity on cosmological models},
	journal = {Proc. Natl. Acad. Sci.},
	volume  = {20},
	pages   = {169--176},
	year    = {1934},
	doi     = {10.1073/pnas.20.3.169}
}

@article{Bondi:1947,
	author  = {Bondi, Hermann},
	title   = {Spherically symmetrical models in general relativity},
	journal = {Mon. Not. Roy. Astron. Soc.},
	volume  = {107},
	pages   = {410--425},
	year    = {1947},
	doi     = {10.1093/mnras/107.5-6.410}
}

@article{tHooft:1993dmi,
	author = "'t Hooft, Gerard",
	title = "{Dimensional reduction in quantum gravity}",
	eprint = "gr-qc/9310026",
	archivePrefix = "arXiv",
	reportNumber = "THU-93-26",
	journal = "Conf. Proc. C",
	volume = "930308",
	pages = "284--296",
	year = "1993"
}

@article{Kodama:1979vn,
	author = "Kodama, Hideo",
	title = "{Conserved Energy Flux for the
	Spherically Symmetric System and the
	Backreaction Problem in the Black Hole
	Evaporation}",
	journal = "Prog. Theor. Phys.",
	volume = "63",
	pages = "1217--1228",
	year = "1980",
	doi = "10.1143/PTP.63.1217"
}

@article{Cai:2005ra,
	author = "Cai, Rong-Gen and Kim, Sang Pyo",
	title = "{First Law of Thermodynamics and
	Friedmann Equations of
	Friedmann-Robertson-Walker Universe}",
	journal = "JHEP",
	volume = "02",
	pages = "050",
	year = "2005",
	eprint = "hep-th/0501055",
	archivePrefix = "arXiv",
	doi = "10.1088/1126-6708/2005/02/050"
}

@article{Hayward:1994bu,
	author = "Hayward, Sean A.",
	title = "{Gravitational Energy in Spherical
	Symmetry}",
	journal = "Phys. Rev. D",
	volume = "53",
	pages = "1938--1949",
	year = "1996",
	eprint = "gr-qc/9408002",
	archivePrefix = "arXiv",
	doi = "10.1103/PhysRevD.53.1938"
}

@article{Akbar:2006kj,
	author = "Akbar, M. and Cai, Rong-Gen",
	title = "{Thermodynamic Behavior of Friedmann
	Equation at Apparent Horizon of FRW
	Universe}",
	journal = "Phys. Rev. D",
	volume = "75",
	pages = "084003",
	year = "2007",
	eprint = "hep-th/0609128",
	archivePrefix = "arXiv",
	doi = "10.1103/PhysRevD.75.084003"
}

@article{Einstein:1945id,
	author = "Einstein, Albert and Straus, Ernst G.",
	title = "{The influence of the expansion of space on the gravitation fields surrounding the individual stars}",
	doi = "10.1103/RevModPhys.17.120",
	journal = "Rev. Mod. Phys.",
	volume = "17",
	pages = "120--124",
	year = "1945"
}

@article{Einstein:1946zz,
	author = "Einstein, A. and Straus, E. G.",
	title = "{Corrections and Additional Remarks to our Paper: The Influence of the Expansion of Space on the Gravitation Fields Surrounding the Individual Stars}",
	doi = "10.1103/RevModPhys.18.148",
	journal = "Rev. Mod. Phys.",
	volume = "18",
	pages = "148--149",
	year = "1946"
}

@article{Oppenheimer:1939ue,
	author = "Oppenheimer, J. R. and Snyder, H.",
	title = "{On Continued gravitational contraction}",
	doi = "10.1103/PhysRev.56.455",
	journal = "Phys. Rev.",
	volume = "56",
	pages = "455--459",
	year = "1939"
}

@article{Cai:2007bh,
	author = "Cai, Rong-Gen",
	editor = "Kenmoku, Masakatsu and Sasaki, Misao",
	title = "{Thermodynamics of apparent horizon in brane world scenarios}",
	eprint = "0712.2142",
	archivePrefix = "arXiv",
	primaryClass = "hep-th",
	reportNumber = "CAS-KITPC-ITP-027",
	doi = "10.1143/PTPS.172.100",
	journal = "Prog. Theor. Phys. Suppl.",
	volume = "172",
	pages = "100--109",
	year = "2008"
}

@article{Sanchez:2022xfh,
	author = "Sanchez, Luis M. and Quevedo, Hernando",
	title = "{Thermodynamics of the FLRW apparent horizon}",
	eprint = "2208.05729",
	archivePrefix = "arXiv",
	primaryClass = "gr-qc",
	doi = "10.1016/j.physletb.2023.137778",
	journal = "Phys. Lett. B",
	volume = "839",
	pages = "137778",
	year = "2023"
}

@article{Gong:2007md,
	author = "Gong, Yungui and Wang, Anzhong",
	title = "{The Friedmann equations and thermodynamics of apparent horizons}",
	eprint = "0704.0793",
	archivePrefix = "arXiv",
	primaryClass = "hep-th",
	doi = "10.1103/PhysRevLett.99.211301",
	journal = "Phys. Rev. Lett.",
	volume = "99",
	pages = "211301",
	year = "2007"
}

@article{Hayward:2008jq,
	author = "Hayward, S. A. and Di Criscienzo, R. and Vanzo, L. and Nadalini, M. and Zerbini, S.",
	title = "{Local Hawking temperature for dynamical black holes}",
	eprint = "0806.0014",
	archivePrefix = "arXiv",
	primaryClass = "gr-qc",
	doi = "10.1088/0264-9381/26/6/062001",
	journal = "Class. Quant. Grav.",
	volume = "26",
	pages = "062001",
	year = "2009"
}

@article{Hayward:1997jp,
	author = "Hayward, Sean A.",
	title = "{Unified first law of black hole dynamics and relativistic thermodynamics}",
	eprint = "gr-qc/9710089",
	archivePrefix = "arXiv",
	doi = "10.1088/0264-9381/15/10/017",
	journal = "Class. Quant. Grav.",
	volume = "15",
	pages = "3147--3162",
	year = "1998"
}

@article{Cai:2006rs,
	author = "Cai, Rong-Gen and Cao, Li-Ming",
	title = "{Unified first law and thermodynamics of apparent horizon in FRW universe}",
	eprint = "gr-qc/0611071",
	archivePrefix = "arXiv",
	doi = "10.1103/PhysRevD.75.064008",
	journal = "Phys. Rev. D",
	volume = "75",
	pages = "064008",
	year = "2007"
}

@article{Carballo-Rubio:2026out,
	author = "Carballo-Rubio, Ra{\'u}l and Coviello, Chiara and Vellucci, Vania",
	title = "{Regularizing gravity in the presence of matter fields}",
	eprint = "2611.27367",
	archivePrefix = "arXiv",
	primaryClass = "gr-qc",
	month = "11",
	year = "2026"
}

@misc{Beckedorff1962,
  author       = {Beckedorff, David L.},
  title        = {Terminal Configurations of Stellar Evolution},
  howpublished = {Senior thesis, Department of Mathematics,
                  Princeton University},
  year         = {1962},
  url          = {https://dataspace.princeton.edu/handle/88435/dsp019593tx34r}
}

@book{MTW1973,
  author    = {Misner, Charles W. and Thorne, Kip S.
               and Wheeler, John Archibald},
  title     = {Gravitation},
  publisher = {W. H. Freeman},
  address   = {San Francisco},
  year      = {1973}
}

@book{ZeldovichNovikov1983,
  author    = {Zel'dovich, Yakov B. and Novikov, Igor D.},
  title     = {Relativistic Astrophysics, Volume 2:
               The Structure and Evolution of the Universe},
  publisher = {University of Chicago Press},
  address   = {Chicago},
  year      = {1983}
}

@book{Stephani1990,
  author    = {Stephani, Hans},
  title     = {General Relativity:
               An Introduction to the Theory of the Gravitational Field},
  edition   = {2},
  publisher = {Cambridge University Press},
  address   = {Cambridge},
  year      = {1990}
}

@misc{GellerBloomfieldGuth2018,
  author        = {Geller, Sarah R. and Bloomfield, Jolyon K.
                   and Guth, Alan H.},
  title         = {Mass of a Patch of an {FRW} Universe},
  year          = {2018},
  eprint        = {1801.02249},
  archivePrefix = {arXiv},
  primaryClass  = {gr-qc}
}

@article{Isichei:2024hsp,
	author = "Isichei, Raymond and Magueijo, Joao",
	title = "{Attractive voids}",
	eprint = "2406.18979",
	archivePrefix = "arXiv",
	primaryClass = "gr-qc",
	doi = "10.1142/S0218271825500452",
	journal = "Int. J. Mod. Phys. D",
	volume = "34",
	number = "11",
	pages = "2550045",
	year = "2025"
}

@article{Ling:2026kjp,
	author = "Ling, Yi and Yang, Jinsong and Yu, Zhangping and Zhang, Cong",
	title = "{Static Vacuum Geometry Encodes Gravitational Collapse and Cosmology}",
	eprint = "2611.02358",
	archivePrefix = "arXiv",
	primaryClass = "gr-qc",
	month = "11",
	year = "2026"
}

@article{BorissovaToAppear,
	author = "Borissova, Johanna and Carballo-Rubio, Ra\'ul and Di Filippo, Francesco and Liberati, Stefano",
	title = "{To appear}",
	eprint = "26XX.YYYY",
	archivePrefix = "arXiv",
	primaryClass = "gr-qc",
	month = "10",
	year = "2026"
}

@article{Liu:2026iou,
	author = "Liu, Jia-Zhou and Wei, Shao-Wen and Liu, Yu-Xiao",
	title = "{An asymptotically conical regular black hole in four-dimensional nonpolynomial quasitopological gravity}",
	eprint = "2610.35248",
	archivePrefix = "arXiv",
	primaryClass = "gr-qc",
	month = "10",
	year = "2026"
}

@article{Borissova:2026kwu,
	author = "Borissova, Johanna",
	title = "{On mass inflation and late-time divergences in limiting-curvature regular black holes}",
	eprint = "2611.04618",
	archivePrefix = "arXiv",
	primaryClass = "gr-qc",
	reportNumber = "Imperial/TP/2026/JB/08",
	month = "11",
	year = "2026"
}

@article{Bueno:2026wjt,
	author = "Bueno, Pablo and Cano, Pablo A. and Hennigar, Robie A. and Murcia, {\'A}ngel J. and Vicente-Cano, Aitor",
	title = "{Thin shells in Lovelock and Quasi-topological gravities}",
	eprint = "2610.18977",
	archivePrefix = "arXiv",
	primaryClass = "gr-qc",
	month = "10",
	year = "2026"
}

@article{Bueno:2026bby,
	author = "Bueno, Pablo and Cano, Pablo A. and Hennigar, Robie A. and Moreno, Javier and Murcia, {\'A}ngel J. and van der Velde, Guido",
	title = "{Logarithmic correction to the entropy of near-extremal higher-curvature black holes}",
	eprint = "2609.07801",
	archivePrefix = "arXiv",
	primaryClass = "hep-th",
	month = "9",
	year = "2026"
}

@article{Liu:2026zzd,
	author = "Liu, Hong-Lin and Feng, Zhong-Wen and Jiang, Qing-Quan and Zhou, Xia and Mu, Xue-Ling",
	title = "{Globally regular charged black holes in non-polynomial quasi-topological gravity with Born-Infeld electrodynamics}",
	eprint = "2609.07576",
	archivePrefix = "arXiv",
	primaryClass = "gr-qc",
	month = "9",
	year = "2026"
}

@article{Colleaux:2026hat,
	author = "Coll{\'e}aux, Aimeric",
	title = "{Rational regular black holes in non-polynomial gravity}",
	eprint = "2608.17158",
	archivePrefix = "arXiv",
	primaryClass = "gr-qc",
	month = "8",
	year = "2026"
}

@article{Borissova:2026prd,
	author = "Borissova, Johanna",
	title = "{Formation of extremal regular black holes}",
	eprint = "2608.02908",
	archivePrefix = "arXiv",
	primaryClass = "gr-qc",
	reportNumber = "Imperial/TP/2026/JB/07",
	month = "8",
	year = "2026"
}

@article{Thaalba:2026abz,
	author = "Thaalba, Farid and Arrechea, Julio and Liberati, Stefano",
	title = "{A parity selection rule for regular black holes}",
	eprint = "2608.02481",
	archivePrefix = "arXiv",
	primaryClass = "gr-qc",
	month = "8",
	year = "2026"
}

@article{Carballo-Rubio:2026mvj,
	author = "Carballo-Rubio, Ra{\'u}l and Coviello, Chiara and Vellucci, Vania",
	title = "{Charging up regular black holes}",
	eprint = "2607.07831",
	archivePrefix = "arXiv",
	primaryClass = "gr-qc",
	month = "7",
	year = "2026"
}

@article{Borissova:2026rbi,
	author = "Borissova, Johanna",
	title = "{gttgrr=-1 black hole thermodynamics in general quasitopological gravity}",
	eprint = "2604.24101",
	archivePrefix = "arXiv",
	primaryClass = "gr-qc",
	reportNumber = "Imperial/TP/2026/JB/05",
	doi = "10.1103/gbdk-xm4c",
	journal = "Phys. Rev. D",
	volume = "114",
	number = "6",
	pages = "064038",
	year = "2026"
}

@article{Arrechea:2026ngi,
	author = "Arrechea, Julio and Carballo-Rubio, Ra{\'u}l and Visser, Matt",
	title = "{Effective geometrostatics of spherical stars beyond general relativity}",
	eprint = "2603.24269",
	archivePrefix = "arXiv",
	primaryClass = "gr-qc",
	doi = "10.1103/b892-6ys4",
	journal = "Phys. Rev. D",
	volume = "114",
	number = "2",
	pages = "024081",
	year = "2026"
}

@article{Borissova:2026klg,
	author = "Borissova, Johanna and Magueijo, Jo{\~a}o",
	title = "{Modified Friedmann equations and non-singular cosmologies in d = 4 non-polynomial quasi-topological gravities}",
	eprint = "2603.17654",
	archivePrefix = "arXiv",
	primaryClass = "gr-qc",
	reportNumber = "Imperial/TP/2026/JB/04",
	doi = "10.1088/1475-7516/2026/07/045",
	journal = "JCAP",
	volume = "07",
	pages = "045",
	year = "2026"
}

@article{Bueno:2026dln,
	author = "Bueno, Pablo and Hennigar, Robie A. and Murcia, {\'A}ngel J. and Vicente-Cano, Aitor",
	title = "{Regular geometries from singular matter in quasitopological gravity}",
	eprint = "2603.10110",
	archivePrefix = "arXiv",
	primaryClass = "gr-qc",
	doi = "10.1103/3mk3-j8vs",
	journal = "Phys. Rev. D",
	volume = "114",
	number = "2",
	pages = "024070",
	year = "2026"
}

@article{Borissova:2026krh,
	author = "Borissova, Johanna",
	title = "{All 2D generalized dilaton theories from d{\ensuremath{\geq}}4 gravities}",
	eprint = "2603.06786",
	archivePrefix = "arXiv",
	primaryClass = "hep-th",
	reportNumber = "Imperial/TP/2026/JB/03",
	doi = "10.1103/v3j1-j6jg",
	journal = "Phys. Rev. D",
	volume = "113",
	number = "12",
	pages = "124088",
	year = "2026"
}

@article{Konoplya:2026gim,
	author = "Konoplya, R. A.",
	title = "{Quasinormal modes of four-dimensional regular black holes in quasi-topological gravity: Overtones{\textquoteright} outburst via WKB method}",
	eprint = "2603.03189",
	archivePrefix = "arXiv",
	primaryClass = "gr-qc",
	doi = "10.1016/j.physletb.2026.140386",
	journal = "Phys. Lett. B",
	volume = "876",
	pages = "140386",
	year = "2026"
}

@article{Borissova:2026wmn,
	author = "Borissova, Johanna and Carballo-Rubio, Ra{\'u}l",
	title = "{Regular black holes from pure gravity in four dimensions}",
	eprint = "2602.16773",
	archivePrefix = "arXiv",
	primaryClass = "gr-qc",
	reportNumber = "Imperial/TP/2026/JB/02",
	doi = "10.1103/6x2z-qbkh",
	journal = "Phys. Rev. D",
	volume = "113",
	number = "12",
	pages = "124004",
	year = "2026"
}

@article{Borissova:2026dlz,
	author = "Borissova, Johanna and Carballo-Rubio, Ra{\'u}l",
	title = "{Effective geometrodynamics for renormalization-group improved black-hole spacetimes in spherical symmetry}",
	eprint = "2601.17115",
	archivePrefix = "arXiv",
	primaryClass = "gr-qc",
	reportNumber = "Imperial/TP/2026/JB/01",
	doi = "10.1088/1475-7516/2026/05/023",
	journal = "JCAP",
	volume = "05",
	pages = "023",
	year = "2026"
}

@article{Bueno:2025tli,
	author = "Bueno, Pablo and Hennigar, Robie A. and Murcia, {\'A}ngel J. and Vicente-Cano, Aitor",
	title = "{Buchdahl limits in theories with regular black holes}",
	eprint = "2512.19796",
	archivePrefix = "arXiv",
	primaryClass = "gr-qc",
	doi = "10.1103/mcrq-6fl3",
	journal = "Phys. Rev. D",
	volume = "113",
	number = "8",
	pages = "084008",
	year = "2026"
}

@article{Bueno:2025qjk,
	author = "Bueno, Pablo and Hennigar, Robie A. and Murcia, {\'A}ngel J.",
	title = "{Birkhoff implies quasi-topological}",
	eprint = "2510.25823",
	archivePrefix = "arXiv",
	primaryClass = "gr-qc",
	doi = "10.1088/1361-6382/ae6600",
	journal = "Class. Quant. Grav.",
	volume = "43",
	number = "9",
	pages = "095020",
	year = "2026"
}

@article{Bueno:2025zaj,
	author = "Bueno, Pablo and Cano, Pablo A. and Hennigar, Robie A. and Murcia, {\'A}ngel J.",
	title = "{Regular black hole formation in four-dimensional nonpolynomial gravities}",
	eprint = "2509.19016",
	archivePrefix = "arXiv",
	primaryClass = "gr-qc",
	doi = "10.1103/8f3j-zcxh",
	journal = "Phys. Rev. D",
	volume = "113",
	number = "2",
	pages = "024019",
	year = "2026"
}

@article{Carballo-Rubio:2025ntd,
	author = "Carballo-Rubio, Ra{\'u}l",
	title = "{Master field equations for spherically symmetric gravitational fields beyond general relativity}",
	eprint = "2507.15920",
	archivePrefix = "arXiv",
	primaryClass = "gr-qc",
	doi = "10.1038/s41467-026-69035-6",
	journal = "Nature Commun.",
	volume = "17",
	number = "1",
	pages = "1399",
	year = "2026"
}

@article{Boyanov:2025pes,
	author = "Boyanov, Valentin and Carballo-Rubio, Ra{\'u}l",
	title = "{Regular Vaidya Solutions of Effective Gravitational Theories}",
	eprint = "2506.14875",
	archivePrefix = "arXiv",
	primaryClass = "gr-qc",
	doi = "10.1103/3ng1-y6vs",
	journal = "Phys. Rev. Lett.",
	volume = "136",
	number = "17",
	pages = "171403",
	year = "2026"
}

@article{Aguayo:2025xfi,
	author = "Aguayo, Monserrat and Gajardo, Leonardo and Grandi, Nicol{\'a}s and Moreno, Javier and Oliva, Julio and Reyes, Mart{\'\i}n",
	title = "{Holographic explorations of regular black holes in pure gravity}",
	eprint = "2505.11736",
	archivePrefix = "arXiv",
	primaryClass = "hep-th",
	doi = "10.1007/JHEP09(2025)030",
	journal = "JHEP",
	volume = "09",
	pages = "030",
	year = "2025"
}

@article{Hennigar:2025yqm,
	author = "Hennigar, Robie A. and Kubiz{\v{n}}{\'a}k, David and Murk, Sebastian and Soranidis, Ioannis",
	title = "{Thermodynamics of regular black holes in anti-de Sitter space}",
	eprint = "2505.11623",
	archivePrefix = "arXiv",
	primaryClass = "gr-qc",
	doi = "10.1007/JHEP11(2025)121",
	journal = "JHEP",
	volume = "11",
	pages = "121",
	year = "2025"
}

@article{Bueno:2025gjg,
	author = "Bueno, Pablo and Cano, Pablo A. and Hennigar, Robie A. and Murcia, {\'A}ngel J. and Vicente-Cano, Aitor",
	title = "{Regular black holes from Oppenheimer-Snyder collapse}",
	eprint = "2505.09680",
	archivePrefix = "arXiv",
	primaryClass = "gr-qc",
	doi = "10.1103/qrbb-mdvm",
	journal = "Phys. Rev. D",
	volume = "112",
	number = "6",
	pages = "064039",
	year = "2025"
}

@article{Bueno:2024eig,
	author = "Bueno, Pablo and Cano, Pablo A. and Hennigar, Robie A. and Murcia, {\'A}ngel J.",
	title = "{Dynamical Formation of Regular Black Holes}",
	eprint = "2412.02742",
	archivePrefix = "arXiv",
	primaryClass = "gr-qc",
	doi = "10.1103/PhysRevLett.134.181401",
	journal = "Phys. Rev. Lett.",
	volume = "134",
	number = "18",
	pages = "181401",
	year = "2025"
}

@article{Bueno:2024zsx,
	author = "Bueno, Pablo and Cano, Pablo A. and Hennigar, Robie A. and Murcia, {\'A}ngel J.",
	title = "{Regular black holes from thin-shell collapse}",
	eprint = "2412.02740",
	archivePrefix = "arXiv",
	primaryClass = "gr-qc",
	doi = "10.1103/PhysRevD.111.104009",
	journal = "Phys. Rev. D",
	volume = "111",
	number = "10",
	pages = "104009",
	year = "2025"
}

@article{Frolov:2024hhe,
	author = "Frolov, Valeri P. and Koek, Alex and Soto, Jose Pinedo and Zelnikov, Andrei",
	title = "{Regular black holes inspired by quasitopological gravity}",
	eprint = "2411.16050",
	archivePrefix = "arXiv",
	primaryClass = "gr-qc",
	reportNumber = "Alberta Thy 11-24",
	doi = "10.1103/PhysRevD.111.044034",
	journal = "Phys. Rev. D",
	volume = "111",
	number = "4",
	pages = "044034",
	year = "2025"
}

@article{Frausto:2024egp,
	author = "Frausto, Guillermo and Kol{\'a}{\v{r}}, Ivan and M{\'a}lek, Tom{\'a}{\v{s}} and Torre, Charles",
	title = "{Symmetry reduction of gravitational Lagrangians}",
	eprint = "2410.11036",
	archivePrefix = "arXiv",
	primaryClass = "gr-qc",
	doi = "10.1103/PhysRevD.111.064062",
	journal = "Phys. Rev. D",
	volume = "111",
	number = "6",
	pages = "064062",
	year = "2025"
}

@article{Bueno:2024dgm,
	author = "Bueno, Pablo and Cano, Pablo A. and Hennigar, Robie A.",
	title = "{Regular black holes from pure gravity}",
	eprint = "2403.04827",
	archivePrefix = "arXiv",
	primaryClass = "gr-qc",
	doi = "10.1016/j.physletb.2025.139260",
	journal = "Phys. Lett. B",
	volume = "861",
	pages = "139260",
	year = "2025"
}

@article{Moreno:2023rfl,
	author = "Moreno, Javier and Murcia, {\'A}ngel J.",
	title = "{Classification of generalized quasitopological gravities}",
	eprint = "2304.08510",
	archivePrefix = "arXiv",
	primaryClass = "gr-qc",
	doi = "10.1103/PhysRevD.108.044016",
	journal = "Phys. Rev. D",
	volume = "108",
	number = "4",
	pages = "044016",
	year = "2023"
}

@article{Bueno:2022res,
	author = "Bueno, Pablo and Cano, Pablo A. and Hennigar, Robie A. and Lu, Mengqi and Moreno, Javier",
	title = "{Generalized quasi-topological gravities: the whole shebang}",
	eprint = "2203.05589",
	archivePrefix = "arXiv",
	primaryClass = "hep-th",
	reportNumber = "CERN-TH-2022-038",
	doi = "10.1088/1361-6382/aca236",
	journal = "Class. Quant. Grav.",
	volume = "40",
	number = "1",
	pages = "015004",
	year = "2023"
}

@article{Bueno:2019ycr,
	author = "Bueno, Pablo and Cano, Pablo A. and Hennigar, Robie A.",
	title = "{(Generalized) quasi-topological gravities at all orders}",
	eprint = "1909.07983",
	archivePrefix = "arXiv",
	primaryClass = "hep-th",
	reportNumber = "IFT-UAM/CSIC-19-124",
	doi = "10.1088/1361-6382/ab5410",
	journal = "Class. Quant. Grav.",
	volume = "37",
	number = "1",
	pages = "015002",
	year = "2020"
}

@article{Bueno:2019ltp,
	author = "Bueno, Pablo and Cano, Pablo A. and Moreno, Javier and Murcia, {\'A}ngel",
	title = "{All higher-curvature gravities as Generalized quasi-topological gravities}",
	eprint = "1906.00987",
	archivePrefix = "arXiv",
	primaryClass = "hep-th",
	doi = "10.1007/JHEP11(2019)062",
	journal = "JHEP",
	volume = "11",
	pages = "062",
	year = "2019"
}

@article{Kobayashi:2019hrl,
	author = "Kobayashi, Tsutomu",
	title = "{Horndeski theory and beyond: a review}",
	eprint = "1901.07183",
	archivePrefix = "arXiv",
	primaryClass = "gr-qc",
	reportNumber = "RUP-19-3",
	doi = "10.1088/1361-6633/ab2429",
	journal = "Rept. Prog. Phys.",
	volume = "82",
	number = "8",
	pages = "086901",
	year = "2019"
}

@phdthesis{Colleaux:2019ckh,
	author = "Colleaux, Aimeric",
	title = "{Regular black hole and cosmological spacetimes in Non-Polynomial Gravity theories}",
	school = "Trento U.",
	month = "6",
	year = "2019"
}

@article{Takahashi:2018yzc,
	author = "Takahashi, Kazufumi and Kobayashi, Tsutomu",
	title = "{Generalized 2D dilaton gravity and kinetic gravity braiding}",
	eprint = "1812.08847",
	archivePrefix = "arXiv",
	primaryClass = "gr-qc",
	reportNumber = "RUP-18-35",
	doi = "10.1088/1361-6382/ab1355",
	journal = "Class. Quant. Grav.",
	volume = "36",
	number = "9",
	pages = "095003",
	year = "2019"
}

@article{Colleaux:2017ibe,
	author = "Coll{\'e}aux, Aimeric and Chinaglia, Stefano and Zerbini, Sergio",
	title = "{Nonpolynomial Lagrangian approach to regular black holes}",
	eprint = "1712.03730",
	archivePrefix = "arXiv",
	primaryClass = "gr-qc",
	doi = "10.1142/S0218271818300021",
	journal = "Int. J. Mod. Phys. D",
	volume = "27",
	number = "03",
	pages = "1830002",
	year = "2018"
}

@article{Cisterna:2017umf,
	author = "Cisterna, Adolfo and Guajardo, Luis and Hassaine, Mokhtar and Oliva, Julio",
	title = "{Quintic quasi-topological gravity}",
	eprint = "1702.04676",
	archivePrefix = "arXiv",
	primaryClass = "hep-th",
	doi = "10.1007/JHEP04(2017)066",
	journal = "JHEP",
	volume = "04",
	pages = "066",
	year = "2017"
}

@article{Kunstatter:2015vxa,
	author = "Kunstatter, Gabor and Maeda, Hideki and Taves, Tim",
	title = "{New 2D dilaton gravity for nonsingular black holes}",
	eprint = "1509.06746",
	archivePrefix = "arXiv",
	primaryClass = "gr-qc",
	doi = "10.1088/0264-9381/33/10/105005",
	journal = "Class. Quant. Grav.",
	volume = "33",
	number = "10",
	pages = "105005",
	year = "2016"
}

@article{Taves:2014laa,
	author = "Taves, Tim and Kunstatter, Gabor",
	title = "{Modelling the evaporation of nonsingular black holes}",
	eprint = "1408.1444",
	archivePrefix = "arXiv",
	primaryClass = "gr-qc",
	doi = "10.1103/PhysRevD.90.124062",
	journal = "Phys. Rev. D",
	volume = "90",
	number = "12",
	pages = "124062",
	year = "2014"
}

@article{Cropp:2013zxi,
	author = "Cropp, Bethan and Liberati, Stefano and Visser, Matt",
	title = "{Surface gravities for non-Killing horizons}",
	eprint = "1302.2383",
	archivePrefix = "arXiv",
	primaryClass = "gr-qc",
	doi = "10.1088/0264-9381/30/12/125001",
	journal = "Class. Quant. Grav.",
	volume = "30",
	pages = "125001",
	year = "2013"
}

@article{Padmanabhan:2013xyr,
	author = "Padmanabhan, T. and Kothawala, D.",
	title = "{Lanczos-Lovelock models of gravity}",
	eprint = "1302.2151",
	archivePrefix = "arXiv",
	primaryClass = "gr-qc",
	doi = "10.1016/j.physrep.2013.05.007",
	journal = "Phys. Rept.",
	volume = "531",
	pages = "115--171",
	year = "2013"
}

@article{Dehghani:2011vu,
	author = "Dehghani, M. H. and Bazrafshan, A. and Mann, R. B. and Mehdizadeh, M. R. and Ghanaatian, M. and Vahidinia, M. H.",
	title = "{Black Holes in Quartic Quasitopological Gravity}",
	eprint = "1109.4708",
	archivePrefix = "arXiv",
	primaryClass = "hep-th",
	doi = "10.1103/PhysRevD.85.104009",
	journal = "Phys. Rev. D",
	volume = "85",
	pages = "104009",
	year = "2012"
}

@article{Kobayashi:2011nu,
	author = "Kobayashi, Tsutomu and Yamaguchi, Masahide and Yokoyama, Jun'ichi",
	title = "{Generalized G-inflation: Inflation with the most general second-order field equations}",
	eprint = "1105.5723",
	archivePrefix = "arXiv",
	primaryClass = "hep-th",
	reportNumber = "KUNS-2339, RESCEU-9-11",
	doi = "10.1143/PTP.126.511",
	journal = "Prog. Theor. Phys.",
	volume = "126",
	pages = "511--529",
	year = "2011"
}

@article{Myers:2010jv,
	author = "Myers, Robert C. and Paulos, Miguel F. and Sinha, Aninda",
	title = "{Holographic studies of quasi-topological gravity}",
	eprint = "1004.2055",
	archivePrefix = "arXiv",
	primaryClass = "hep-th",
	reportNumber = "DAMTP-2010-28",
	doi = "10.1007/JHEP08(2010)035",
	journal = "JHEP",
	volume = "08",
	pages = "035",
	year = "2010"
}

@article{Oliva:2010eb,
	author = "Oliva, Julio and Ray, Sourya",
	title = "{A new cubic theory of gravity in five dimensions: Black hole, Birkhoff's theorem and C-function}",
	eprint = "1003.4773",
	archivePrefix = "arXiv",
	primaryClass = "gr-qc",
	reportNumber = "CECS-PHY-10-03",
	doi = "10.1088/0264-9381/27/22/225002",
	journal = "Class. Quant. Grav.",
	volume = "27",
	pages = "225002",
	year = "2010"
}

@article{Maeda:2007uu,
	author = "Maeda, Hideki and Nozawa, Masato",
	title = "{Generalized Misner-Sharp quasi-local mass in Einstein-Gauss-Bonnet gravity}",
	eprint = "0709.1199",
	archivePrefix = "arXiv",
	primaryClass = "hep-th",
	reportNumber = "CECS-PHY-07-10",
	doi = "10.1103/PhysRevD.77.064031",
	journal = "Phys. Rev. D",
	volume = "77",
	pages = "064031",
	year = "2008"
}

@article{Hayward:2005gi,
	author = "Hayward, Sean A.",
	title = "{Formation and evaporation of regular black holes}",
	eprint = "gr-qc/0506126",
	archivePrefix = "arXiv",
	doi = "10.1103/PhysRevLett.96.031103",
	journal = "Phys. Rev. Lett.",
	volume = "96",
	pages = "031103",
	year = "2006"
}

@article{Deser:2003up,
	author = "Deser, Stanley and Tekin, Bayram",
	title = "{Shortcuts to high symmetry solutions in gravitational theories}",
	eprint = "gr-qc/0306114",
	archivePrefix = "arXiv",
	reportNumber = "BRX-TH-520",
	doi = "10.1088/0264-9381/20/22/011",
	journal = "Class. Quant. Grav.",
	volume = "20",
	pages = "4877--4884",
	year = "2003"
}

@article{Iyer:1994ys,
	author = "Iyer, Vivek and Wald, Robert M.",
	title = "{Some properties of Noether charge and a proposal for dynamical black hole entropy}",
	eprint = "gr-qc/9403028",
	archivePrefix = "arXiv",
	doi = "10.1103/PhysRevD.50.846",
	journal = "Phys. Rev. D",
	volume = "50",
	pages = "846--864",
	year = "1994"
}

@article{Wald:1993nt,
	author = "Wald, Robert M.",
	title = "{Black hole entropy is the Noether charge}",
	eprint = "gr-qc/9307038",
	archivePrefix = "arXiv",
	reportNumber = "EFI-93-42",
	doi = "10.1103/PhysRevD.48.R3427",
	journal = "Phys. Rev. D",
	volume = "48",
	number = "8",
	pages = "R3427--R3431",
	year = "1993"
}

@article{Markov:1984ii,
	author = "Markov, M. A.",
	title = "{Problems of a perpetually oscillating universe}",
	doi = "10.1016/0003-4916(84)90004-6",
	journal = "Annals Phys.",
	volume = "155",
	pages = "333--357",
	year = "1984"
}

@article{Markov:1982rcm,
	author = "Markov, M.A",
	title = "{Limiting density of matter as a universal law of nature}",
	journal = "Letters to ZhETF",
	volume = "36",
	pages = "214",
	year = "1982"
}

@article{Palais:1979rca,
	author = "Palais, Richard S.",
	title = "{The principle of symmetric criticality}",
	doi = "10.1007/BF01941322",
	journal = "Commun. Math. Phys.",
	volume = "69",
	number = "1",
	pages = "19--30",
	year = "1979"
}

@article{Hawking:1978jz,
	author = "Hawking, S. W.",
	title = "{Quantum Gravity and Path Integrals}",
	doi = "10.1103/PhysRevD.18.1747",
	journal = "Phys. Rev. D",
	volume = "18",
	pages = "1747--1753",
	year = "1978"
}

@article{Gibbons:1976ue,
	author = "Gibbons, G. W. and Hawking, S. W.",
	title = "{Action Integrals and Partition Functions in Quantum Gravity}",
	reportNumber = "PRINT-76-0995 (CAMBRIDGE)",
	doi = "10.1103/PhysRevD.15.2752",
	journal = "Phys. Rev. D",
	volume = "15",
	pages = "2752--2756",
	year = "1977"
}

@article{Hawking:1975vcx,
	author = "Hawking, S. W.",
	editor = "Gibbons, G. W. and Hawking, S. W.",
	title = "{Particle Creation by Black Holes}",
	doi = "10.1007/BF02345020",
	journal = "Commun. Math. Phys.",
	volume = "43",
	pages = "199--220",
	year = "1975",
	note = "[Erratum: Commun.Math.Phys. 46, 206 (1976)]"
}

@article{Horndeski:1974wa,
	author = "Horndeski, Gregory Walter",
	title = "{Second-order scalar-tensor field equations in a four-dimensional space}",
	doi = "10.1007/BF01807638",
	journal = "Int. J. Theor. Phys.",
	volume = "10",
	pages = "363--384",
	year = "1974"
}

@article{Bekenstein:1973ur,
	author = "Bekenstein, Jacob D.",
	title = "{Black holes and entropy}",
	doi = "10.1103/PhysRevD.7.2333",
	journal = "Phys. Rev. D",
	volume = "7",
	pages = "2333--2346",
	year = "1973"
}

@article{Lovelock:1971yv,
	author = "Lovelock, D.",
	title = "{The Einstein tensor and its generalizations}",
	doi = "10.1063/1.1665613",
	journal = "J. Math. Phys.",
	volume = "12",
	pages = "498--501",
	year = "1971"
}

@article{Lovelock:1970zsf,
	author = "Lovelock, David",
	title = "{Divergence-free tensorial concomitants}",
	doi = "10.1007/BF01817753",
	journal = "Aequat. Math.",
	volume = "4",
	number = "1",
	pages = "127--138",
	year = "1970"
}

@article{Misner:1964je,
	author = "Misner, Charles W. and Sharp, David H.",
	title = "{Relativistic equations for adiabatic, spherically symmetric gravitational collapse}",
	doi = "10.1103/PhysRev.136.B571",
	journal = "Phys. Rev.",
	volume = "136",
	pages = "B571--B576",
	year = "1964"
}

@article{Arnowitt:1962hi,
	author = "Arnowitt, Richard L. and Deser, Stanley and Misner, Charles W.",
	title = "{The Dynamics of general relativity}",
	eprint = "gr-qc/0405109",
	archivePrefix = "arXiv",
	doi = "10.1007/s10714-008-0661-1",
	journal = "Gen. Rel. Grav.",
	volume = "40",
	pages = "1997--2027",
	year = "2008"
}

@article{Arnowitt:1959ah,
	author = "Arnowitt, Richard L. and Deser, Stanley and Misner, Charles W.",
	title = "{Dynamical Structure and Definition of Energy in General Relativity}",
	doi = "10.1103/PhysRev.116.1322",
	journal = "Phys. Rev.",
	volume = "116",
	pages = "1322--1330",
	year = "1959"
}

@article{Lanczos:1938sf,
	author = "Lanczos, Cornelius",
	title = "{A Remarkable property of the Riemann-Christoffel tensor in four dimensions}",
	doi = "10.2307/1968467",
	journal = "Annals Math.",
	volume = "39",
	pages = "842--850",
	year = "1938"
}

\end{document}